\documentclass[aps,prl,twocolumn,superscriptaddress,longbibliography,floatfix]{revtex4-2}
\usepackage{amsmath,amssymb,graphicx,bm,xcolor,dsfont}
\usepackage[colorlinks=true,linkcolor=blue,citecolor=blue,urlcolor=blue]{hyperref}
\newcommand{\ii}{\mathrm{i}}
\newcommand{\Dadj}{\Delta_{\rm adj}}

\newcommand{\KYS}{KYbSe$_2$}
\newcommand{\NYS}{NaYbSe$_2$}

\begin{document}

\title{Electric-field control of the Dirac spin liquid in spin--orbit-coupled triangular magnets}

\author{Yasir Iqbal}
\email{yiqbal@physics.iitm.ac.in}
\affiliation{Department of Physics, Indian Institute of Technology Madras, Chennai 600036, India}

\begin{abstract}
The Dirac spin liquid proposed for triangular Yb magnets is a critical state with universal exponents, which its reported signatures do not fix. We show that its leading uniform instability transforms as the vector spin chirality, which strong spin--orbit coupling makes an electric dipole, so an electric field couples to it linearly. The field gaps the spinons and orders the spins in a $120^\circ$ state whose handedness follows the field. For KYbSe$_2$ and NaYbSe$_2$ we predict dielectric, microwave and pyroelectric signals that calibrate the coupling and measure the scaling dimension of this instability.
\end{abstract}

\maketitle

Quantum spin liquids are magnets whose spins remain strongly correlated but do not order, even at zero temperature.
A prominent example is the U(1) Dirac spin liquid (DSL), in which the spins break up into fermions (spinons) with a Dirac spectrum coupled to an emergent gauge field, described at low energy by quantum electrodynamics in 2+1 dimensions
with $N_f=4$ fermion flavors~\cite{Song2019,Song2020}. It has been proposed as the ground state of the triangular-lattice Heisenberg model with nearest- and next-nearest-neighbor exchange $J_1$ and $J_2$~\cite{Iqbal2016,Hu2019,Wietek2024}. This model approximately describes the Yb magnets \KYS\ and \NYS, candidate or
proximate spin liquids~\cite{Ranjith2019,Dai2021,Scheie2024}. Experiments increasingly report spin-liquid behavior in triangular Yb magnets, a continuum of neutron
scattering~\cite{Scheie2024arXiv,Bag2024} and, in YbZn$_2$GaO$_5$, a $T^2$ specific heat taken as evidence for the
DSL~\cite{Bag2024}. Such signatures are not specific to the DSL, and with no order parameter the DSL is hard to tell from a
disordered or weakly ordered magnet. A sharper test needs an external field that couples directly to the perturbation that most
easily destroys the spin liquid, because its response carries the universal exponents.

\begin{figure*}[t]
\includegraphics[width=\textwidth]{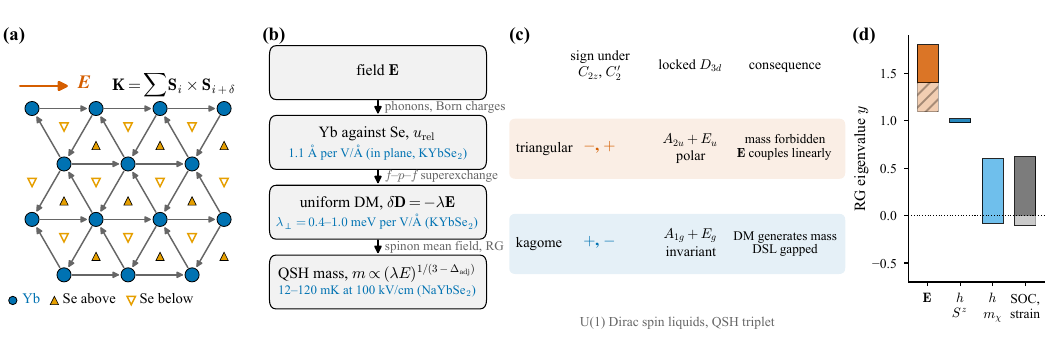}
\caption{Electric field and the triangular Dirac spin liquid. (a) Yb layer of \KYS\ with the Se ions above
($\blacktriangle$) and below ($\triangledown$) and the bonds oriented counterclockwise around up triangles, which
define the vector chirality $\bm K$ of Eq.~\eqref{eq:K}. (b) Chain from the field to the Dirac mass, with the \KYS\
couplings and the \NYS\ mass derived below. The field displaces Yb against Se by $u_{\rm rel}$, creating a uniform
DM vector $\delta\bm D=-\lambda\bm E$ and hence a QSH mass. (c) Signs of the QSH triplet under $C_{2z}$ and $C_2'$
and its representation under the locked point group $D_{3d}$, acting jointly on positions and spins (about a site for the triangular lattice, about a hexagon
center for kagome) for the triangular and kagome Dirac spin liquids of Song \emph{et al.}~\cite{Song2019,Song2020}.
(d) Renormalization-group eigenvalues (growth rates) of uniform perturbations. The field $\bm E$ reaches the QSH masses with eigenvalue $3-\Dadj$ for $\Dadj=1.2$ to $1.6$ (hatched down to 1.1 for $\Dadj$ near 1.9). A magnetic field $h$ reaches the
conserved spin density and, at second order in spin--orbit coupling or orbitally, the time-reversal-odd chiral mass
$m_\chi$. Spin--orbit coupling and shear strain reach four-fermion operators, irrelevant if the DSL of the isotropic model is stable (lower end schematic) and at most 0.62 at large $N_f$.}
\label{fig:summary}
\end{figure*}

For the DSL the candidates are masses of its Dirac fermions, which open a gap. Fifteen of them form a single multiplet
of an emergent flavor symmetry, and on the triangular lattice only three are uniform, that is, carry zero lattice momentum~\cite{Song2019,Song2020}. They are called quantum-spin-Hall (QSH)
masses, because the gap they open gives the spinons a quantized spin Hall response. The monopoles, events that change the emergent flux by $2\pi$, have a comparable or lower scaling dimension $\Delta_M$ but carry nonzero momentum~\cite{Song2019,Song2020}, so the three QSH masses are
the leading uniform instability of the DSL. A uniform field coupled linearly to them would open a gap in the spin liquid
and, through the power law of the response, measure their scaling dimension $\Dadj$, a universal number of the DSL.

The cleanest such field in an insulator would be electric, but an electric field normally barely touches the spins. With full spin
rotation symmetry it reaches them only through spin-singlet combinations, and in the DSL the most important of these
are the conserved spin and gauge currents, which give a weak microwave absorption growing as $\omega^2$~\cite{NgLee2007,Potter2013}.
Spin--orbit coupling opens further channels. Potter, Senthil and Lee showed that on the kagome lattice the field can
then reach the spin current~\cite{Potter2013}, and magnetoelectric couplings proposed for kagome spin liquids require
broken time reversal~\cite{KimPenc2026}. For other spin liquids, electric fields have been proposed to act on the
Majorana spectrum of the Kitaev spin liquid together with a magnetic field~\cite{FuruyaSato2024,Noh2024,Chari2021}, to
tune Dzyaloshinskii--Moriya (DM) couplings in moir\'e WSe$_2$~\cite{PanWuDasSarma2020,Kiese2022}, and to change the
exchange at second order in the field~\cite{LantagneHurtubise2017,Schultz2024}. For the Yb magnets no linear coupling to the QSH masses has been identified.

Here we show that strong spin--orbit coupling supplies this coupling in the Yb magnets
[Fig.~\ref{fig:summary}]. A QSH mass has opposite signs for spinons of opposite spin. A coupling $\bm S_i\times\bm S_j$ between neighboring spins
shifts the phase of the spinon hopping oppositely for the two spins. Its sum over oriented bonds [Fig.~\ref{fig:summary}(a)], the
vector chirality $\bm K=\sum_{\langle ij\rangle}\bm S_i\times\bm S_j$, produces such a mass. The QSH masses thus have the symmetry of $\bm K$~\cite{Song2019,IqbalPRB2026}. An electric dipole is even under time reversal, odd under inversion and rotates with the crystal. The chirality $\bm K$ is even under time reversal, since it contains two spins. Inversion leaves each spin unchanged but reverses every bond, so it turns $\bm S_i\times\bm S_j$ into $\bm S_j\times\bm S_i$ and flips the sign of $\bm K$. Strong spin--orbit coupling ties the spins to the lattice, so $\bm K$ rotates with the crystal and hence transforms as an electric dipole. In a
$120^\circ$ state the spins turn in the same sense along every oriented bond, so $\bm S_i\times\bm S_j$ is the same on all of
them. The resulting $\bm K$ allows a polarization, as in trigonal
$120^\circ$ magnets~\cite{Kenzelmann2007,KaplanMahanti2011,White2013,Mitamura2014,Seki2008}.
The spin-current mechanism of spiral magnets gives none, since its bond contributions, along
$\bm\delta\times(\bm S_i\times\bm S_j)$ for a bond $\bm\delta$, add to
zero~\cite{KNB2005,Arima2007,Jia2007,Seki2008,Kimura2008}. The product $\bm E\cdot\bm K$ is invariant under
all crystal symmetries, including inversion, and time reversal, so it is allowed without the magnetic field or broken time reversal that
the Kitaev and magnetoelectric proposals above require.

The electric field is then the most relevant of the uniform perturbations whose scaling dimensions have been estimated~\cite{Song2020,SenChitra1995,Motrunich2006,He2022,IqbalPRB2026}
[Fig.~\ref{fig:summary}(d)]. In a stable DSL it opens a gap and drives the spins into $120^\circ$ order whose handedness
follows the sign of $\bm E$, and we estimate the coupling for \KYS\ and \NYS. The dielectric constant at 1 to 2\,K
and the polarization of ordered \KYS\ then measure the coupling, and the dielectric response under bias and the microwave
absorption measure $\Dadj$ independently.

\emph{Polar chirality.}---These predictions rest on how the QSH masses transform under the crystal symmetries of
\KYS\ and \NYS\ (space group R$\bar3$m). Each Yb site has $D_{3d}$ symmetry, with twofold axes $C_2'$ along the Yb--Yb
bonds and inversion centers at every site and bond center~\cite{Xing2021,Rau2018,IqbalPRL2026}, and strong
spin--orbit coupling locks the pseudospin of the Yb$^{3+}$ ground Kramers doublet to the lattice. The QSH masses
are $Q^a=\bar\psi\sigma^a\psi$ ($a=x,y,z$), with $\psi$ the Dirac spinor and $\sigma^a$ the Pauli matrices on its spin
index, and the chirality is
\begin{equation}
\bm K=\sum_{i}\sum_{\bm\delta=\bm a_1,\bm a_2,\bm a_3}\bm S_i\times\bm S_{i+\bm\delta},
\label{eq:K}
\end{equation}
with $\bm a_1+\bm a_2+\bm a_3=0$ oriented counterclockwise around up triangles. In the parton description,
$\bm S_i=\frac12f_i^\dagger\bm\sigma f_i$, the spinons $f_i$ of the DSL hop with amplitudes $\propto\chi_{ij}$ and flux 0 through up and
$\pi$ through down triangles (the $[0,\pi]$-flux state). The mean-field (Fock) decoupling of $K^a$ is $\propto\ii\chi_{ij}f_j^\dagger\sigma^af_i+{\rm h.c.}$ on each oriented
bond, which at the Dirac points is the mass $Q^a$ and no other~\cite{IqbalPRB2026,SM}. Since $\bm K$ is a polar vector, $Q^z$ transforms like $E_z$ and $(Q^x,Q^y)$ like $(E_x,E_y)$
(End Matter). The layer dipole moment therefore contains $\bm K$ at linear order,
\begin{equation}
H_E=-\sum_{a}\lambda_a E_aK^a,\qquad \lambda_x=\lambda_y\equiv\lambda_\perp,\quad\lambda_z\equiv\lambda_\parallel ,
\label{eq:HE}
\end{equation}
which by Eq.~\eqref{eq:K} is a DM interaction $\delta\bm D\cdot(\bm S_i\times\bm S_j)$ with the same $\delta D_a=-\lambda_aE_a$ on every oriented bond. A polarization linear in the
bond chirality is known for Kitaev materials~\cite{Bolens2018}. With full spin rotation symmetry $\bm K$ would be a
spin vector, so Eq.~\eqref{eq:HE} exists only because of the spin--orbit locking.

Locking alone does not suffice, because the masses must also be odd under inversion, as $\bm E$ is. On the kagome lattice
they are even~\cite{Song2019,Song2020}, and the field cannot reach them linearly. Their $c$-axis component is
invariant under all crystal symmetries, so the out-of-plane DM interaction generates it~\cite{Hermele2008} and gaps the spin
liquid without any field [Fig.~\ref{fig:summary}(c)]. On the triangular lattice all three masses are odd under inversion. The crystal
has inversion centers and therefore generates none of them, so spin--orbit coupling leaves the DSL
gapless~\cite{IqbalPRL2026,IqbalPRB2026}. A uniform static field generates them only if it is odd under inversion and even under time reversal.
Magnetic fields and strain are even under inversion, so of the three only $\bm E$ qualifies. A mirror in the layer plane would forbid the
coupling (End Matter). Hence, the inversion symmetry that
protects the triangular DSL against spin--orbit coupling is the one that makes it electrically tunable.

\emph{Field-induced gap and order.}---The strength of this tuning follows from the criticality of a stable DSL below the spinon
cutoff $\Lambda$. At the cutoff a weak static field along $a$ contributes the mean-field mass $A\lambda E$, with $A$ the mass per unit DM field and
$\lambda=\lambda_a$ [Eq.~\eqref{eq:lambda} below], a small fraction $A\lambda E/\Lambda$ of the energy. Toward lower energy $\omega$ this fraction
grows as $(\Lambda/\omega)^{3-\Dadj}$, and it reaches one at the Dirac mass of the spinons,
\begin{equation}
m=\Lambda\left|\frac{A\,\lambda E}{\Lambda}\right|^{1/(3-\Dadj)},
\label{eq:gap}
\end{equation}
with the sign of $\delta D$. The exponent $1/(3-\Dadj)$ is below 1, so at weak
fields the mass far exceeds the mean-field value $A\lambda E$. Estimates of $\Dadj$ lie mostly between 1.2 and 1.6, with 1.43 at second
order in $1/N_f$~\cite{Chester2016,Gracey1993,Zerf2018,Albayrak2022,KarthikNarayanan2016a}, and near 1.9 in the largest lattice simulation~\cite{Feng2026}. Results below use 1.2 to 1.6. The prefactor is known only at
mean-field level, so $m$ is an order-of-magnitude estimate of the scale below which the spin liquid changes state.

Below this scale the spins order. The gapped spinons have a quantized spin Hall response, which binds spin to the flux of the emergent gauge field. The monopoles that insert this flux therefore carry spin $\pm1$ along the mass axis and the momentum of the K point~\cite{Song2019,Song2020}. Their condensation produces coplanar $120^\circ$ order in the plane normal to the mass
axis, with a vector chirality whose sign follows that of the mass~\cite{Song2019}, and hence that of $\bm E$.
Exact diagonalization with the DM term of a $c$-axis field supports this order for DM strengths down to
$0.1J_1$. Reference~\cite{HeYuLi2026} proposed instead a unique gapped state that breaks no symmetry, although its variational phase diagram shows the
DM interaction enlarging the $120^\circ$ region. With one Kramers doublet per unit cell, filling constraints of the
Lieb--Schultz--Mattis type exclude such a state and allow a gapped state only if it breaks
translation or time reversal or is topologically ordered~\cite{Watanabe2015}. For a $c$-axis field, which conserves $S^z$, the same follows at zero
magnetization~\cite{Oshikawa2000}. For the far weaker DM interaction of
realistic fields, the order rests on the monopole argument, which assumes a stable
DSL~\cite{SM}. With rotation symmetry about the mass axis, thermal fluctuations of the angle $\theta$ of the order within its plane
would destroy long-range order in one layer. Spin--orbit anisotropy prevents this through an energy $\propto\cos6\theta$
with six minima, the lowest harmonic allowed by the lattice and time reversal, and so does the interlayer coupling~\cite{SM,IqbalPRB2026}.
The electric field thus turns a stable DSL into a $120^\circ$ magnet of chosen handedness on the energy scale $m$.

\emph{Coupling and materials.}---The field reaches the spins through the lattice, which sets $\lambda$ and with it the scale $m$ in a given crystal. It displaces Yb against its six Se
neighbors, by $u_{\rm rel}=1.1$\,\AA\ per V/\AA\ in the plane and 0.32 along $c$ in \KYS, computed by
density-functional perturbation theory~\cite{Baroni2001,QE2009,QE2017} on the measured
cell~\cite{Xing2021,SM}. Inversion centers at the bond midpoints forbid DM interactions, and this polar displacement removes them, creating a uniform DM vector
$|\delta D_a|=J_1|c_a| u_{\rm rel}|E_a|$. We obtain $c_a$, the DM vector per unit exchange and unit displacement, from
the superexchange of Rau and Gingras~\cite{Rau2018} through the two bridging Se and the measured crystal field~\cite{Scheie2023} (End Matter). With $J_1=0.438$\,meV~\cite{Scheie2024} the couplings are
\begin{equation}
\lambda_\perp=0.39\text{ to }0.97\ \tfrac{\text{meV}}{\text{V/\AA}},\qquad
\lambda_\parallel=0.004\text{ to }0.17\ \tfrac{\text{meV}}{\text{V/\AA}}.
\label{eq:lambda}
\end{equation}
Over the grid of superexchange parameters the in-plane coupling keeps one sign and lies within a factor of about
1.6 of its median. The $c$-axis coupling is smaller, with Eq.~\eqref{eq:lambda} giving the central 80\% of its grid values, and its sign is
not fixed~\cite{SM}. For \NYS\ the same calculation gives $\lambda_\perp=0.49$ to 1.32 and $\lambda_\parallel=0.01$ to
0.17\,meV per V/\AA, with $J_1=0.551(10)$\,meV from a provisional Hamiltonian~\cite{Scheie2024,Gray2003,Zhang2021,Ranjith2019,SM}. An in-plane field
of 100\,kV/cm induces a DM interaction of about $10^{-3}J_1$.

\begin{figure}[t]
\includegraphics[width=\columnwidth]{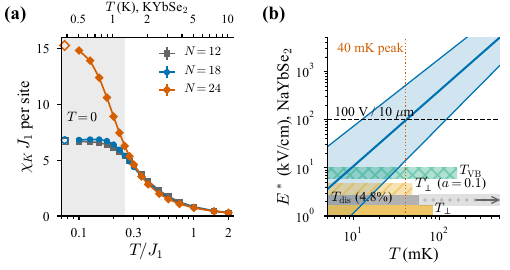}
\caption{Chirality susceptibility and crossover field. (a) Chirality susceptibility $\chi_K$ per site of the
$J_1$--$J_2$ model at $J_2/J_1=0.044$ (\KYS) on 12 and 18 sites (full diagonalization) and 24 sites (finite-temperature
Lanczos, mean and standard error); open symbols give the ground-state values, and in the shaded range the clusters
disagree. (b) Crossover field $E^*(T)$ of Eq.~\eqref{eq:Estar} for \NYS\ over the ranges of $\lambda_\perp$, $A$ and
$\Dadj=1.2$ to 1.6 (band) and at $\Dadj=1.43$, $A=0.26$ and $\lambda_\perp=0.8$\,meV per V/\AA\ (thick line), with
100\,V across 10\,$\mu$m (dashed). Bars give $T_\perp$ for $\Dadj\ge1.2$ (largest at 1.2), $T_\perp'$ for an anisotropic
fraction of 0.1 and $\Delta_M=1.0$ to 1.2 (hatched), and $T_{\rm dis}$ for 4.8\% antisites bound to their vacancies,
extended (stippled) to the lower bound for uncompensated ones at $\Dadj=1.2$, which reaches 0.7\,K off scale (arrow),
and $T_{\rm VB}$ for exchange changes of 1 to 5\% (cross-hatched); these bars, $T_s$ and $T_a$ are defined in the End Matter, and the
dotted line marks the susceptibility peak at 40\,mK~\cite{Scheie2024arXiv}.}
\label{fig:response}
\end{figure}

The consequences of such a small DM interaction depend on the ground state and thus differ for the two compounds. \KYS, with $J_2/J_1=0.044$, lies just on the $120^\circ$ side of the spin-liquid window of the $J_1$--$J_2$ model~\cite{Iqbal2016,Hu2019,Wietek2024,Scheie2023} and
orders at $T_N=0.29$\,K. It still tests the coupling, since $\lambda$ sets its paramagnetic
dielectric response and ordered-state polarization. \NYS, with $J_2/J_1=0.071(15)$, lies at the edge of the
window and shows no magnetic order down to 40 to 50\,mK~\cite{Dai2021,Ranjith2019}, although a frequency-dependent
susceptibility peak appears at 40\,mK~\cite{Scheie2024arXiv} and the nature of its ground state is
open~\cite{Dai2021,Scheie2024}. With the parton mean-field
values $A=0.19$ to $0.34$ and $\Lambda=0.92J_1$~\cite{SM}, an in-plane field of 100\,kV/cm produces a mean-field mass
of 1.1 to 5\,mK, which Eq.~\eqref{eq:gap} raises to 12 to 120\,mK [Fig.~\ref{fig:response}(b)]. This range includes
temperatures already reached, so if \NYS\ hosts the DSL, field-induced order is within reach, provided the competing scales are smaller.

\emph{Competing scales.}---The most important of these scales comes from the coupling itself, which also turns charged defects
into a random field on the same mass and so sets the requirements on samples. An antisite Yb$^{3+}$ on an alkali
site carries an extra charge, and its electric field acts through $\lambda$ as a random QSH mass~\cite{IqbalPRB2026},
which ends the critical regime at a temperature that grows with the defect density. The uniform field wins only if its
mass exceeds this scale [Fig.~\ref{fig:response}(b), End Matter], which at 100\,kV/cm requires an antisite density of
order 0.3 to 2.5\% for uncompensated defects, comparable to the $(0.2\pm0.3)\%$ site mixing of \KYS~\cite{Scheie2023}
but well below the 4.8\% reported for \NYS\ crystals~\cite{Dai2021}. Bound antisites are weaker but must still stay
below 2.3\% at $\Dadj=1.2$, and random exchange near any defect lowers these thresholds further. In these \NYS\ crystals
the estimated disorder scales are
comparable to the 40\,mK susceptibility feature, which disorder may therefore set, so site mixing should be measured on
every candidate crystal. In clean crystals two scales remain. Interlayer coupling ends two-dimensional criticality at low temperature. Its strongest
channel would join the spin-triplet monopoles, whose phase advances by $2\pi/3$ from site to site. Each Yb
sits above the center of a triangle of the next layer, so isotropic exchange with these three sites adds three phases that cancel,
and the anisotropic and weaker channels that remain act below 140\,mK at most. Easy-plane
anisotropy has the scaling dimension of the isotropic four-fermion term, so it is irrelevant whenever the DSL is stable
and otherwise orders the spins in the plane below 23\,mK to 2\,K~\cite{SM}. These scales bound the critical regime from below, but the coupling itself can be measured above it, in the paramagnet.

\emph{Dielectric response.}---In the paramagnet the dielectric constant $\varepsilon$ gives the coupling, because the field couples to
$\bm K$ and $\varepsilon$ measures how strongly the chirality fluctuates. The chirality adds
$\delta\varepsilon_{aa}=\lambda_a^2\chi_K/(\varepsilon_{\rm vac}v)$, with $\chi_K$ the static susceptibility of $K^a$
per Yb, $v$ the volume per Yb and $\varepsilon_{\rm vac}$ the vacuum permittivity. Well above the critical
regime the correlated paramagnet sets $\chi_K$, which we compute by exact
diagonalization on clusters of up to 24 sites [Fig.~\ref{fig:response}(a), End Matter,
SM]. At $T=0.3J_1$ (1.5\,K in \KYS\ and 1.9\,K in \NYS), $\chi_K=4.6/J_1$ at
$J_2/J_1=0.044$ and $3.7/J_1$ at 0.07, to about 10\%. The chirality channel then raises the in-plane
dielectric constant by a relative $1.7\times10^{-4}$ to $1.0\times10^{-3}$ in \KYS\ and $1.7\times10^{-4}$ to
$1.2\times10^{-3}$ in \NYS, hundreds to thousands of times the resolution of a commercial capacitance
bridge with interdigitated electrodes of 10\,$\mu$m gap on the cleaved $ab$ face~\cite{AH2700A,SM}. Other sources of a
dielectric anomaly behave differently. Exchange striction, the change of exchange as the field displaces the ions, lowers $\varepsilon$
and is weaker than the chirality channel below about $0.5J_1$, so the anomaly is positive at low temperature and may
change sign on warming~\cite{SM}. The Yb doublets, at centrosymmetric sites, have no linear Stark effect. Relaxing defect dipoles
would make the response depend on the bridge frequency, unlike the far faster spins. A capacitance measurement near 1 to 2\,K would
therefore determine $|\lambda_\perp|$, in compounds where, to our knowledge, no dielectric, pyroelectric
or magnetoelectric data exist.

On cooling into the critical regime the singular part of this signal varies as $T^{2\Dadj-3}$, a weak
divergence for $\Dadj<3/2$ and a cusp above. A static bias $E$ cuts it off. The bias opens the gap $m$ of
Eq.~\eqref{eq:gap}, and once $m$ exceeds $T$ the critical growth stops.
Measured with a small ac field after subtraction of the regular part, which is analytic in
$E^2$, the anomaly collapses onto one curve, $\delta\varepsilon_{\rm s}(E,T)=\delta\varepsilon_{\rm
s}(0,T)\,\mathcal F(E/E^*)$, with $\mathcal F$ a scaling function and $E^*$ the bias at which $m(E^*)=T$,
\begin{equation}
E^*=\frac{\Lambda}{A|\lambda|}\left(\frac{T}{\Lambda}\right)^{3-\Dadj}.
\label{eq:Estar}
\end{equation}
The crossover field grows as $T^{3-\Dadj}$ and so measures the scaling dimension,
provided the competing scales lie well below the measurement temperature. For \NYS\ at 50\,mK Eq.~\eqref{eq:Estar} gives, to order of magnitude, 21 to 700\,kV/cm, centered near 140\,kV/cm
[Fig.~\ref{fig:response}(b)], and matching the chirality amplitude to exact diagonalization would lower it 5 to 9 times~\cite{SM}. The same electrodes
reach this range, since 100\,V across their 10\,$\mu$m gap gives 100\,kV/cm within about one gap of the surface.

\emph{Microwave absorption.}---A second measurement of $\Dadj$ needs neither bias nor electrodes, because the critical fluctuations of the chirality absorb microwaves. They add $\sigma(\omega)=\omega\lambda^2\chi_K''(\omega)/v$ to the in-plane conductivity. At criticality $\chi_K''\propto\omega^{2\Dadj-3}$, so $\sigma\propto\omega^{2\Dadj-2}$~\cite{HuhPunkSachdev2013}, with an exponent of 0.4 to 1.2. The conserved currents give
only $\sigma\propto\omega^2$~\cite{Potter2013}, so the chirality channel dominates at low enough frequency. The scaling needs $\hbar\omega$ above $k_BT$ and the competing scales and below about $0.3J_1$, where the critical regime ends. For \NYS\ this window runs from about 2\,GHz, if both lie below 100\,mK, to 40\,GHz. A rough estimate at 40\,GHz, with $\chi_K''$ replaced by the paramagnetic $\chi_K(0.3J_1)$, gives $\sigma=7\times10^{-5}$ to
$5\times10^{-4}\,\Omega^{-1}$cm$^{-1}$ and a loss tangent of $2\times10^{-4}$ to $10^{-3}$ within reach of cavity perturbation, or about 60 times less with the mean-field amplitude~\cite{SM}. Its frequency exponent then gives $\Dadj$.

\emph{Polarization of ordered \KYS.}---The critical signals depend on the still open ground state of \NYS, and every signal so far involves
only $\lambda_\perp$. The ordered neighbor \KYS\ needs no spin liquid and gives $\lambda_\parallel$, because the same
coupling should make its $120^\circ$ order ferroelectric. Equation~\eqref{eq:HE} turns the uniform chirality of this order into a polarization
$P_a=\lambda_a\langle K^a\rangle/(Nv)$ whose sign follows the handedness. \KYS\ orders at $(\frac13,\frac13,0)$ with
a moment fraction $f=0.39$ of the maximum~\cite{Scheie2023}. Its moment direction, canting and chirality stacking
have not been refined~\cite{ScheiePC}, and they decide the components of $\bm P$ and whether the layers add.
In-plane moments give $\bm K$ along $c$. Short-range bond correlations beyond the reduced ordered moment then raise
$\langle K^z\rangle/N$ from 0.10 to 0.27~\cite{SM}, and the central 80\% of the $\lambda_\parallel$ grid gives $P_z=0.16$ to
$6.5\,\mu$C/m$^2$, comparable to or below RbFe(MoO$_4$)$_2$ and
Ba$_3$(Co,Mn)Nb$_2$O$_9$~\cite{Kenzelmann2007,Mitamura2014,LeeCo2014,LeeMn2014}. Zero is not excluded, since $\lambda_\parallel$ may
change sign. A spin plane containing $c$ turns $\bm K$ into the layer and gives an in-plane polarization through the larger $\lambda_\perp$, as in R$\bar3$m
CuCrO$_2$~\cite{Kimura2008,Seki2008}. Layers of opposite handedness would cancel. A single-$\bm k$
structure gives every layer the same handedness, and field cooling may select one through correlated regions near $T_N$, although the field adds at most 0.1\,mK per
site~\cite{SM}. A plate 2.5\,mm square and 0.1\,mm thick, cooled
through $T_N$ in 10\,kV/cm and warmed at zero field, releases a pyroelectric charge of 1 to 40\,pC. The charge gives $|\lambda_\parallel|$ and tests the
symmetry argument whether or not \NYS\ hosts the DSL.

\emph{Outlook.}---Strong spin--orbit coupling makes the leading uniform instability of the triangular DSL an electric
dipole, and the inversion symmetry that keeps the DSL gapless leaves the electric field as the only uniform static probe that
reaches it. The field sets the handedness of $120^\circ$ order and measures
the critical exponents. Near 1 to 2\,K the in-plane permittivity should rise by a relative $2\times10^{-4}$ to $10^{-3}$, and
field-cooled \KYS\ should release up to 40\,pC, fixing $|\lambda_\perp|$ and $|\lambda_\parallel|$. If \NYS\ hosts
the DSL, its biased dielectric anomaly should collapse with a crossover field growing as $T^{3-\Dadj}$, and its
microwave loss should grow as $\omega^{2\Dadj-2}$, giving two independent values of $\Dadj$. Their agreement would identify the spin liquid by a
universal number that neutron continua and specific heat cannot supply, although other critical states remain
possible. A spinon Fermi surface~\cite{Dai2021} would show no collapse~\cite{SM}. The DSL has also been claimed in
YbZn$_2$GaO$_5$~\cite{Bag2024}, and the approach applies to any triangular magnet with a spin--orbit-locked Kramers
doublet, bond-center inversion, no horizontal mirror and the $[0,\pi]$-flux DSL.

\begin{acknowledgments}
\emph{Acknowledgments.}---Y.I. thanks A.~Scheie for sharing unpublished information on \KYS\ and \NYS. The work of Y.I. was performed, in part, at the Aspen Center for Physics, which is supported
by a grant from the Simons Foundation (1161654, Troyer). This research was also supported in part by grant NSF
PHY-2309135 to the Kavli Institute for Theoretical Physics (KITP). Y.I. acknowledges support from the Abdus Salam
International Centre for Theoretical Physics (ICTP) through the Associates Programme, from the Simons Foundation
through Grant No. 284558FY19, and the International Centre for Theoretical Sciences (ICTS), Bengaluru for
participation in the Discussion Meeting ``Fractionalized Quantum Matter'' (code: ICTS/DMFQM2025/07). The author acknowledges the use of the AI tool Claude Fable 5.2 (Anthropic) to assist with the exact-diagonalization calculations.
\end{acknowledgments}

\emph{Data availability.}---The data that support the findings of this article are available from the author upon
reasonable request.

\section*{End Matter}

\emph{Polar character of $\bm K$ and of the QSH masses.}---Both $\bm K$ and the QSH masses transform under the locked
group $D_{3d}$ as a polar vector, the symmetry of an electric field. A locked operation $g$ maps each spin to
$\det(g)R(g)\bm S$ on the image site, and since $R\bm a\times R\bm b=\det(R)\,R(\bm a\times\bm b)$ for orthogonal $R$,
each bond term $\bm S_i\times\bm S_j$ maps to $\det(g)R(g)$ times the term on the image bond. The threefold rotation
and the twofold axis along $\bm a_1$ permute the oriented bonds $\bm a_1,\bm a_2,\bm a_3$ without reversing them
($C_2'$ fixes $\bm a_1$ and exchanges $\bm a_2$ and $\bm a_3$). Inversion leaves the axial spins unchanged but
reverses every oriented bond, so $\bm K\to-\bm K=R(I)\bm K$. Every generator of $D_{3d}$ therefore sends $\bm K$ to
$R(g)\bm K$, the rule for a polar vector. The QSH masses need one more ingredient, the sign $\rho_L(g)$ that $Q^a$
acquires when $g$ acts on positions alone. A locked operation then gives $Q^a\to\rho_L(g)\det(g)R_{ab}(g)Q^b$, so the
masses are polar exactly when $\rho_L(g)=\det(g)$. Inversion acts on positions in the layer as $C_{2z}=C_6^3$, under
which $Q^a$ is odd~\cite{Song2020}, so $\rho_L(I)=-1=\det(I)$. The identification with $\bm K$ gives
$\rho_L(C_2')=+1$. Hence $Q^z$ transforms as $A_{2u}$ and $(Q^x,Q^y)$ as $E_u$, exactly like $E_z$ and $(E_x,E_y)$,
and the reflection tabulated by Song \emph{et al.} is the mirror containing a bond.

\emph{Other lattices.}---The coupling needs a polar QSH triplet, and the other common lattices do not provide one. A
horizontal mirror $\sigma_h$ fixes positions in the layer and acts on an axial spin as $\mathrm{diag}(-1,-1,1)$, so
where $\sigma_h$ exists, as in $D_{3h}$, $D_{4h}$ and $D_{6h}$, a spin triplet built on the layer cannot be polar. On
the honeycomb and square lattices the nearest-neighbor spinon states also keep an SU(2) gauge
structure~\cite{Affleck1988,Wen2002,HermeleSU2}, and their gauge-invariant masses, the N\'eel and valence-bond masses
and a spin singlet~\cite{HermeleSU2,Wang2017}, include no uniform time-reversal-even spin triplet. Spin--orbit coupling
changes this only in part. On the honeycomb lattice it produces the QSH mass only together with second-neighbor singlet
hopping, which reduces the gauge group to U(1), and on the square lattice the allowed DM interactions reach no mass.
Where a QSH triplet does exist on either lattice, it transforms as $A_{1g}+E_g$ (under $D_{3d}$ for the honeycomb and
$D_{4h}$ for the square lattice), as on the kagome lattice, so the field reaches no mass~\cite{SM}. Of the four
lattices considered here, only the triangular one lets a uniform electric field reach a Dirac mass.

\emph{Lattice response.}---The coupling $\lambda$ depends on how far the field displaces Yb against Se, which we obtain
from density-functional theory and test against the measured structure and Raman lines. The calculations use Quantum
ESPRESSO~\cite{QE2009,QE2017} with PBE, a norm-conserving Yb$^{3+}$ potential with the $4f$ shell in the core generated
with ONCVPSP~\cite{Hamann2013} from PseudoDojo input~\cite{vanSetten2018}, projector-augmented-wave potentials for Na, K
and Se~\cite{DalCorso2014}, a $6\times6\times6$ $k$ mesh, and the measured cell of \KYS\ ($a=4.1149$\,\AA,
$c=22.6911$\,\AA~\cite{Xing2021}) with the Se coordinate relaxed. In \KYS\ the Yb--Se--Yb angle comes out at $93.04^\circ$ against the measured $93.13(2)^\circ$. For \NYS\ on its
measured cell the relaxed Se coordinate, $z=0.2573$ with Yb at the origin, compares with $0.2576(2)$, and the angle
$91.78^\circ$ with $91.93(13)^\circ$, the measured values being derived from the single-crystal
structure~\cite{Gray2003}. For \KYS\ the zone-center modes are $E_u$ 94 and 128, $E_g$ 128, $A_{2u}$ 150 and 175, and
$A_{1g}$ 167\,cm$^{-1}$, the Yb Born charges are $+4.38$ in the plane and $+1.71$ along $c$, and the dielectric
constants are $\varepsilon_\infty=6.29$, $4.48$ and $\varepsilon_0=15.5$, $7.8$. The same calculation for \NYS\ places
the $E_g$ and $A_{1g}$ Raman lines at 128.5 and 167.5\,cm$^{-1}$, against the measured 124.4 and
172.8\,cm$^{-1}$, and the measured $E_g$ line itself moves from about 121 to 126.5\,cm$^{-1}$ between 3 and
260\,K~\cite{Pai2024}. These Raman modes carry no mode charge. The displacement is set by the infrared-active $E_u$
(in-plane) and $A_{2u}$ ($c$-axis) modes, which, like $\varepsilon_0$, have not been measured. By reciprocity the
polarization of Eq.~\eqref{eq:HE} is also the Born-charge dipole of the displacement that the DM force $J_1c\,\bm K$
drives, so the coupling and the polarization rest on the same modes, and infrared reflectivity would test both.

\emph{Exchange derivatives.}---The second input of $\lambda$ is how fast the DM vector grows as the ions move, which we
compute from a superexchange model. The model sums the $f^{13}$--$f^{13}$ processes through the two bridging Se ions
with $f^{12}$ intermediate multiplets~\cite{Rau2018}, uses Slater--Koster hoppings $V_\pi=\rho V_\sigma$ with
$\rho=-0.3$ to $-0.8$ and $V_\sigma\propto r^{-n}$ with $n=4$ to 6, and projects the exchange onto the ground doublet
of the crystal field measured by Scheie \emph{et al.}~\cite{Scheie2023}. For the undistorted bond the DM vector
vanishes, as bond-center inversion requires, and a displacement makes it finite. At $n=5$ the derivatives are
$c_\perp=-1.63$, $-1.19$, $-0.89$ and $c_\parallel=-1.07$, $-0.45$, $-0.03$ per \AA\ for $\rho=-0.3$, $-0.5$, $-0.8$.
With the crystal field of \NYS~\cite{Zhang2021,Ranjith2019,SM} on the \KYS\ geometry, $c_\parallel$ changes sign within the grid
while $c_\perp$ keeps its sign. The in-plane coupling, and with it the in-plane dielectric anomaly, is therefore the
better-determined prediction.

\emph{Disorder and interlayer scales.}---Disorder, interlayer coupling and anisotropy can each cut off the critical DSL below some temperature, and the predictions hold where the field-induced mass or the measurement temperature exceeds these scales. Charged antisites, the
most serious threat, occupy 4.8\% of the Na sites in one study of \NYS~\cite{Dai2021} and $(0.2\pm0.3)\%$ of the K
sites in \KYS~\cite{Scheie2023}. Bound to their compensating vacancies, they give $T_{\rm dis}$ up to 60\,mK in \NYS\ with the mean-field amplitude of $K$, and up to 0.4 to 0.9\,K if the amplitude is matched to exact diagonalization~\cite{SM}. The values below use the mean-field amplitude, and the larger one would lower the bound-antisite density of 16\% to 1.4 to 2.8\%.
Uncompensated, their Coulomb tails act as random QSH masses and give at least 100 to 700\,mK at $\Dadj=1.2$ and 18 to
300\,mK at 1.43 from the two adjacent alkali layers alone. The field-induced mass at 100\,kV/cm prevails below a
density of 16\% for bound antisites at $\Dadj=1.2$, or 2.3\% with weaker short-range screening, and below 0.3, 0.9 and
2.5\% for uncompensated ones at $\Dadj=1.2$, 1.43 and 1.6. Random exchange near defects matters even without
spin--orbit coupling, because it couples to the spin-singlet monopoles with eigenvalue
$4-2\Delta_M$~\cite{IqbalPRB2026}. For exchange changes of 1 to 5\% per antisite it acts below $T_{\rm VB}=5$ to
160\,mK in \NYS. Rhombohedral stacking removes the isotropic interlayer coupling of the spin-triplet monopoles, but
the computed interlayer exchange of \NYS~\cite{Scheie2024,Villanova2023} still couples the fermion bilinears at the M
points of adjacent layers. This ends two-dimensional scaling below $T_\perp=84$\,mK at $\Dadj=1.2$ and 10\,mK at 1.3
and is irrelevant for $\Dadj>3/2$. The same exchange couples the spin-singlet monopoles below $T_s=35$ and 10\,mK at
$\Delta_M=1.0$ and 1.1, and, through its anisotropic part, the triplet monopoles below $T_\perp'=48$ to 140\,mK at
$\Delta_M=1.0$ for an anisotropic fraction of 0.1 to 0.3. Easy-plane anisotropy, a ratio $\Delta_{\rm XXZ}<1$ of the
$zz$ to the in-plane exchange, has the dimension of an SU(2)-invariant four-fermion term. If the DSL is unstable to
it, it favors in-plane order below $T_a=23$\,mK to 2\,K for $\Delta_{\rm XXZ}=0.97$ to 0.5~\cite{SM}. 

\emph{Exact diagonalization.}---The size of the dielectric anomaly rests on the chirality susceptibility of the
$J_1$--$J_2$ Heisenberg model. At zero temperature
$\chi_K=(2/N)\langle0|K^z(H-E_0)^{-1}K^z|0\rangle$, computed in the $S^z=0$ sector on clusters compatible with the
$120^\circ$ order, with the second-neighbor sum over all $3N$ translated bonds. For $J_2/J_1=0$, $0.044$, $0.07$ and
$0.125$ it is $7.78$, $6.70$, $5.91$, $3.93$ (12 sites), $9.11$, $6.81$, $5.62$, $3.88$ (18 sites), and $18.84$,
$15.31$, $13.08$, $8.16$ (24 sites), in units of $1/J_1$. The ground state carries no chirality, but $\chi_K$ is far
from converged. The 24-site cluster, the first with a shortest wrap-around vector longer than $2\sqrt3$, gives about
twice the 18-site value at every $J_2/J_1$. The main text therefore uses a temperature where the cluster curves cross. At finite temperature $\chi_K(T)=(T/N)\,\partial_h^2\ln Z|_{h=0}$ with $Z(h)=\mathrm{Tr}\,e^{-(H-hK^z)/T}$, evaluated from $\ln Z(\pm h)$ at
$h=0.01$ and $0.02$ with Richardson extrapolation in $h$. Because $H-hK^z$ conserves $S^z$ and the lattice momentum,
$\chi_K(T)$ follows from full diagonalization of every block on 12 and 18 sites and from the finite-temperature Lanczos
method~\cite{JaklicPrelovsek1994} on 24 sites, with a statistical error of up to 2.3\%~\cite{SM}. From $T=0.4J_1$
upward $\chi_K$ falls slowly with cluster size, while below $0.25J_1$ the 24-site cluster rises toward its ground-state
value and the smaller ones saturate. The curves cross near $0.3J_1$, which sets the temperature used for
$\chi_K$~\cite{SM}.

\bibliography{arXiv_v1_eDSL}

\clearpage
\onecolumngrid
\setcounter{equation}{0}\setcounter{table}{0}\setcounter{figure}{0}\setcounter{section}{0}
\renewcommand{\thetable}{S\arabic{table}}
\renewcommand{\theequation}{S\arabic{equation}}
\renewcommand{\thefigure}{S\arabic{figure}}
\renewcommand{\thesection}{S\arabic{section}}
\renewcommand{\theHtable}{S\arabic{table}}
\renewcommand{\theHequation}{S\arabic{equation}}
\renewcommand{\theHfigure}{S\arabic{figure}}
\renewcommand{\theHsection}{S\arabic{section}}
\setcounter{secnumdepth}{3}

\begin{center}
{\large\bfseries Supplemental Material for ``Electric-field control of the Dirac spin liquid in spin--orbit-coupled
triangular magnets''}\\[3mm]
Yasir Iqbal\\[1mm]
{\small\itshape Department of Physics, Indian Institute of Technology Madras, Chennai 600036, India}
\end{center}
\vspace{2mm}

\noindent Units are \AA, degrees, cm$^{-1}$, meV and $\mu_B$. Exchange is written as $H=J_1\sum_{\langle ij\rangle}\bm
S_i\cdot\bm S_j+J_2\sum_{\langle\langle ij\rangle\rangle}\bm S_i\cdot\bm S_j$ with $S=1/2$ and each bond counted once.
On a periodic cluster both sums run over all $3N$ translated bonds, so a pair that the wrap reaches twice carries
twice the coupling. The volume per Yb is $v$, $\bm K$ is the vector chirality of Eq.~(1) of the main text,
$\varepsilon_{\rm vac}$ is the vacuum permittivity and $\varepsilon_0$, $\varepsilon_\infty$ are the static and
high-frequency dielectric constants.

\section{Locked transformation of the Dirac masses}

This section derives the representation of the uniform time-reversal-even masses under the spin--orbit-locked
point group for the triangular and kagome U(1) Dirac spin liquids tabulated by Song \emph{et al.}~\cite{Song2019,Song2020}.

\emph{Content of the tables.} The columns for reflection and rotation in Table VII of Ref.~\cite{Song2020} give the
lattice operations of the SU(2)-symmetric spin model. Their projective actions on the Dirac fermions contain no spin
rotation. On the triangular lattice they contain the gauge particle--hole map $\psi\to\ii\sigma^2W\psi^\dagger$, with $W$ acting on the non-spin flavor indices, which
leaves the spin index of $\bar\psi\sigma^a\psi$ unrotated. The entries are therefore pure lattice signs $\rho_L(g)$. The
time-reversal column includes the spin flip and carries over unchanged.

\emph{Locking.} With strong spin--orbit coupling a point operation $g$ acts on the lattice part as in the tables and on
the spin index as on an axial vector, $S\to\det(g)R(g)S$. A spin-triplet mass then transforms as
$Q^a\to\rho_L(g)\det(g)R_{ab}(g)Q^b$, and it is a polar vector when $\rho_L(g)=\det(g)$ for every $g$, i.e.\ odd under
every improper operation and even under every proper one.

\emph{Image of the crystal operations on the layer.} For a flat magnetic layer, inversion $I=C_{2z}\sigma_h$ acts on
positions as the twofold rotation $C_{2z}$ about the inversion center and on an axial spin as the identity. The
in-plane twofold axis $C_2'$ along $\bm n$ acts on positions as the mirror whose line runs along $\bm n$ and rotates spins
by $\pi$ about $\bm n$. A vertical mirror $\sigma_d$ with normal $\bm n$ acts on positions as the mirror whose line is
perpendicular to $\bm n$. Zero-momentum operators are invariant under translations, so the choice among the $C_{2z}$
centers of the layer (site, bond center, plaquette center) does not matter.

\emph{A horizontal mirror forbids a polar triplet.} If the site group contains $\sigma_h$, it fixes every position of
the layer, so a spin triplet built on the layer has $Q^z$ even and $Q^{x,y}$ odd under $\sigma_h$, the opposite of a
polar vector. $D_{3d}$ has no $\sigma_h$, while $D_{3h}$, $D_{4h}$ and $D_{6h}$ have one.

\emph{Two signs.} Under $D_{3d}$ the triplet is $g$ or $u$ according to $\rho_L(I)$, its sign under $C_{2z}$, and its $z$ component
transforms under $C_2'$ as $-\rho_L(C_2')$, because $C_2'$ is proper and reverses $z$. The four possibilities are
$A_{1g}+E_g$ ($C_{2z}$ even, $C_2'$ odd), $A_{2g}+E_g$ (even, even), $A_{1u}+E_u$ (odd, odd) and $A_{2u}+E_u$ (odd,
even). Only the first contains an invariant, and only the last is a polar vector.

\emph{Results.} On the triangular lattice the QSH masses $Q^a=\bar\psi\sigma^a\psi$ are even under translations,
time reversal and the tabulated reflection, and odd under $C_6$~\cite{Song2020}. The tabulated reflection is the
mirror whose line contains a bond, the operation that $C_2'$ induces on the layer, as follows from the transformation of $\bm K$
derived below together with its identification with the QSH masses~\cite{IqbalPRB2026}. Hence $\rho_L(I)=-1$, $\rho_L(C_3)=+1$ and $\rho_L(C_2')=+1$, and the triplet transforms as $A_{2u}+E_u$
under $D_{3d}$. On the kagome lattice the QSH triplet is even under $C_6$~\cite{Song2020}, and its $z$ component is
generated by the out-of-plane DM interaction~\cite{Hermele2008}, so it is invariant, $\rho_L(C_2')=-1$, and the
triplet transforms as $A_{1g}+E_g$ under the point group $D_{3d}$ about a hexagon center. A triplet odd under $C_{2z}$ contains $E_u$ whatever its $C_2'$ sign, so the in-plane coupling requires only
$\rho_L(C_{2z})=-1$ and no $\sigma_h$; twofold axes along the bonds add the $A_{2u}$ coupling along $c$. All three
conditions hold for the Yb site of R$\bar3$m.

\emph{Honeycomb and square lattices.} The nearest-neighbor spinon states of the honeycomb (zero flux) and square
($\pi$ flux) lattices keep an SU(2) gauge structure~\cite{Affleck1988,Wen2002,HermeleSU2}, and their low-energy theory is QCD$_3$ with two flavors of SU(2) fundamentals~\cite{HermeleSU2,Wang2017}. In Wen's SU(2) formalism on finite clusters the invariant gauge group of both ansatzes follows from the link matrices, and the Lorentz-scalar Dirac masses at the 16 Nambu zero modes fall into the classes below. Of the 36 masses, 6 are gauge invariant on each lattice: the N\'eel triplet (odd under
time reversal), the two valence-bond masses (Kekul\'e at K on the honeycomb lattice, columnar at $(\pi,0)$ and
$(0,\pi)$ on the square lattice) and the chiral singlet (odd under time reversal). The count and the N\'eel and valence-bond masses agree with Refs.~\cite{HermeleSU2,Wang2017}, and Ref.~\cite{Wang2017} identifies the singlet on the square lattice as the time-reversal-odd chiral mass. None is a uniform time-reversal-even spin triplet, so the QSH triplet is not a
physical operator of these states. The Kane--Mele hopping projects entirely onto non-invariant masses and reduces the invariant gauge group from SU(2) to U(1), as nontrivial fluxes that commute with each other do~\cite{Wen2002}. On the honeycomb lattice a second-neighbor DM interaction produces it only
through second-neighbor singlet hopping, which vanishes at the SU(2) saddle and reduces the gauge group to U(1) when
present. On the square lattice with site group $D_{4h}$ every bond center is an inversion center and no DM interaction
is allowed, and with $C_{4v}$ the allowed DM interactions project onto no Dirac mass. Nearest-neighbor DM interactions
allowed without bond-center inversion keep SU(2), couple to spin currents and leave the Dirac points gapless. In U(1) states of these lattices, where they arise, the QSH triplet transforms as $A_{1g}+E_g$ under $D_{3d}$ ($A_{1g}+E_{1g}$
under $D_{6h}$) on the honeycomb lattice and as $A_{1g}+E_g$ under $D_{4h}$ on the square lattice, and contains an
invariant as on the kagome lattice. On neither lattice does a uniform electric field couple linearly to a Dirac
mass.

\emph{Lattice operator.} A locked operation $g$ maps each spin to $\det(g)R(g)\bm S$ on the image site, and $R\bm a\times R\bm b=\det(R)\,R(\bm a\times\bm b)$ for orthogonal $R$, so each bond term of $\bm K$ maps to $\det(g)R(g)$ times the term on the image bond. The threefold rotation and the twofold axis along $\bm a_1$ permute the oriented bonds without reversing them, and inversion at a Yb site leaves axial spins unchanged and reverses every oriented bond, so $\bm K\to R(g)\bm K$ for each generator and hence for all twelve operations of $D_{3d}$. Time reversal leaves $\bm K$ invariant because it is bilinear in the spins. The Fock decoupling of
$\bm K$ in the $[0,\pi]$-flux state projects onto the QSH masses alone~\cite{IqbalPRB2026}.

The QSH masses of the triangular Dirac spin liquid therefore form a polar vector, while those of the kagome Dirac
spin liquid contain an invariant.

\section{Renormalization-group eigenvalues of uniform perturbations}

This section collects the inputs of the ranking in the main text. Among zero-momentum operators of the triangular
DSL, those with dimension below 2 are the three QSH masses, since the remaining twelve adjoint masses carry the momenta of
the M points~\cite{Song2020}. The flavor-singlet chiral mass has a larger dimension and is odd under time reversal. The monopoles have
dimension $1.26(8)$ in lattice Monte Carlo and near 1.02 at large $N_f$~\cite{He2022}, and they carry nonzero lattice
momentum~\cite{Song2019,Song2020}. The adjoint dimension is $\Dadj=2-64/(3\pi^2N_f)=1.46$ at first order in $1/N_f$ ($N_f=4$ two-component
fermions)~\cite{Chester2016} and 1.43 at second order~\cite{Gracey1993}, whose $N_f=2$ counts four-component flavors. Pad\'e approximants of the $\epsilon$ expansion of
Zerf \emph{et al.}~\cite{Zerf2018} give 1.26 to 1.35, bootstrap islands built on gap assumptions allow 1.1 to
1.8~\cite{Albayrak2022}, lattice QED$_3$ with Wilson fermions gives the low-mode exponent $p=0.63^{+0.22}_{-0.15}$~\cite{KarthikNarayanan2016a}, so that $\Dadj=2-p=1.37^{+0.15}_{-0.22}$,
quoted as $1.4(2)$ by He \emph{et al.}~\cite{He2022}, and hybrid Monte Carlo of a noncompact lattice gauge model with bond and spin correlators on up to $60\times60$ sites gives $1.90(10)$ and $1.95(7)$ for the bond and spin bilinears~\cite{Feng2026}, which those authors compare with an $\epsilon$-expansion range of 1.75 to 1.95. We use $\Dadj=1.2$ to $1.6$, the
range of most estimates, and give the masses for 1.9 to 1.95 separately. The singular part of the susceptibility of the QSH
mass scales as $T^{2\Dadj-3}$, which diverges weakly for $\Dadj<3/2$, as $T^{-0.14}$ at the second-order $1/N_f$
value, and forms a cusp on a regular background for $\Dadj>3/2$, including the hybrid Monte Carlo values, where the regular part dominates at
low temperature. A field $\bm E$
coupled by Eq.~(2) of the main text has eigenvalue $3-\Dadj=1.4$ to $1.8$. A magnetic field couples linearly to the
conserved spin density, with eigenvalue 1, and to the chiral mass at second order in the spin--orbit anisotropy and,
with SU(2) symmetry, through the orbital coupling to the scalar chirality~\cite{SenChitra1995,Motrunich2006}, with
eigenvalue $3-\Delta_{\rm s}$, where $\Delta_{\rm s}=3.08$ at large $N_f$ and 2.40 to 2.48 in the $\epsilon$
expansion, as compiled in Ref.~\cite{IqbalPRB2026}. The field $\bm E$ also couples to the conserved spin current and to the in-plane topological current, both of
dimension 2. Products of two $2\pi$ monopoles carry flux $4\pi$ and a translation phase, and appear at no zero
momentum~\cite{Song2019,IqbalPRB2026}. The $20'$ part of $\Phi_a^\dagger\Phi_b$ belongs to the four-fermion $20'$
multiplet, of large-$N_f$ dimension $4-64/(\pi^2N_f)\approx2.4$~\cite{He2022}. Its spin--orbit ($A_{1g}$) and shear-strain
($E_g$) members share this dimension with the member allowed by SU(2) symmetry~\cite{Song2019,IqbalPRB2026}, so they are
irrelevant wherever the Heisenberg DSL is stable. At the large-$N_f$ value, where that stability itself fails, their
eigenvalue 0.6 lies below the 1.4 to 1.8 of $\bm E$. Uniform strain also
couples to the stress tensor, of dimension 3. The gap formula $m=\Lambda(A\delta D/\Lambda)^{1/(3-\Dadj)}$ follows from
the scaling of a relevant coupling $\delta D$ with dimension $3-\Dadj$, matched to the mean-field mass $m=A\delta D$ at
the cutoff $\Lambda$, and reduces to the mean-field result at $\Dadj=2$. The matching coefficient is of order one and
not controlled, so $m$ is an order-of-magnitude estimate. The amplitude $A$ itself is discussed under
\emph{Normalization of the chirality} in Sec.~\ref{sec:inputs}.

\emph{State selected by the field.} With $m\bar\psi\sigma^z\psi$ the two spin species carry opposite Chern numbers, and
integrating out the spinons, which couple to $a\pm A_s/2$, gives
$\frac{1}{4\pi}[(a+\frac{A_s}{2})d(a+\frac{A_s}{2})-(a-\frac{A_s}{2})d(a-\frac{A_s}{2})]=\frac{1}{2\pi}a\,dA_s$. The self
Chern--Simons level vanishes, a $2\pi$ flux carries $S^z=\mathrm{sgn}(m)$, and the monopole $\Phi_4\pm\ii\Phi_5$
of Song \emph{et al.}~\cite{Song2020} also carries the momentum K~\cite{Song2019}. For exact rotation symmetry about the mass axis
every monopole power $\Phi^n$ carries $S^z=n$ and is excluded from the action, the flux current is the $S^z$ current,
and the dual photon is the Goldstone mode of in-plane order at K. With spin--orbit anisotropy translation still
excludes single monopoles. Time reversal sends the order parameter $\Phi=\Phi_4\pm\ii\Phi_5$ to $-\Phi^\dagger$, so
every Hermitian combination of $\Phi^3$ and $\Phi^{\dagger3}$ is odd under it; with the translation phase $2\pi/3$
the lowest harmonic that pins the angle $\theta$ of the order is $\cos6\theta$, from charge-6 monopole
terms~\cite{IqbalPRB2026}. The symmetric charge-3 term $\Phi_1\Phi_2\Phi_3+\mathrm{h.c.}$ of Song \emph{et al.}~\cite{Song2019}
involves the spin-singlet monopoles and leaves this angle free. The condensate breaks translation. A uniform out-of-plane
DM interaction realizes this mass on the lattice. Reference~\cite{HeYuLi2026} drops the mutual term (the cancellation
$\mathrm{Tr}\,K=0$ of its Chern--Simons matrix stated before its Eq.~(5)) and proposes a gapped, unique, symmetric state from variational Monte Carlo, whose spin Hall response it finds
nonquantized. One Kramers doublet per unit cell with translation and time reversal excludes such a state even without spin rotation symmetry~\cite{Watanabe2015}, and conserved $S^z$ at half filling per unit cell excludes it independently~\cite{Oshikawa2000}.
For an in-plane field the mass axis lies in the plane, the monopole momenta are unchanged, and the order forms in the
plane normal to $\bm E$, which contains $c$.

Easy-plane exchange anisotropy competes with this choice. It couples to the $A_{1g}$ member of the $20'$ multiplet,
with strength $(1-\Delta_{\rm XXZ})J_1$, between 0.03 and $0.5J_1$ for the estimates of \NYS\ quoted below, while
the field induces a DM interaction of order $10^{-3}J_1$. This member has the dimension of the SU(2)-invariant one, so
the anisotropy is irrelevant wherever the Heisenberg DSL is a stable phase, and the field then selects the state as
above. If the $20'$ dimension lies below 3, as its large-$N_f$ value 2.4 suggests, the Heisenberg DSL is itself
unstable, its SU(2)-invariant member must be tuned near zero, for example by $J_2/J_1$, for the DSL to describe
the material, and the anisotropy then takes over below $T_a\sim J_1(1-\Delta_{\rm XXZ})^{1/(3-\Delta_{20'})}$, 23\,mK to 2\,K
for \NYS\ with the unrounded $\Delta_{20'}=2.38$. Below $T_a$ it favors order of the spins in the plane, the state that a field
along $c$ selects, and an in-plane field acts only through the linear response $\chi_K^{xx}$.

Exact diagonalization of the $J_1$--$J_2$ model with $H_D=D\sum\hat z\cdot(\bm S_i\times\bm S_{i+\bm\delta})$ on the oriented bonds of Eq.~(1) of the main text, which conserves $S^z$, tests this on 12, 18 and 24 sites at $J_2/J_1=0.044$, 0.07 and 0.125 and $D/J_1=0$, 0.02, 0.05, 0.1, 0.2 and 0.3. The nonzero values exceed the field-induced $10^{-3}J_1$ by factors of 20 to 300, so the calculation tests the endpoint and leaves the regime of small $D$ to the argument
above. On every cluster the in-plane structure factor at K grows and the out-of-plane one falls as $D$ increases. The
ground state stays unique at zero momentum without level crossings, and for $D\geq0.1J_1$ the lowest states with
$S^z=1$ and 2 lie at $-\mathrm K$ and $-2\mathrm K$. On 24 sites at $J_2/J_1=0.125$ the ratio of the $S^z=2$ and $S^z=1$ gaps rises from 2.73 at
$D=0$ to 3.49, 3.81 and 3.96 at $D/J_1=0.05$, 0.1 and 0.2, approaching the rotor value 4, and $N\Delta_1$ is nearly
independent of $N$ for $D\geq0.2J_1$. On 24 sites at $J_2/J_1=0.125$ the lowest singlet excitation, at the M point, moves up from $0.13J_1$ to $0.44J_1$ between $D=0$ and $0.1J_1$. At $D\leq0.05J_1$ the product $N\Delta_1$ is not monotonic in $N$, so these
clusters do not decide the small-$D$ regime, and at $D=0.3J_1$ the induced $\langle K^z\rangle/N$ is about its classical value, $3\sin120^\circ/4=0.65$. The data are consistent with $120^\circ$ order for $D\gtrsim0.1J_1$.

\section{Lattice response from density-functional perturbation theory}

This section documents the lattice inputs and their comparison with experiment.

\emph{Method.} Quantum ESPRESSO 7.6~\cite{QE2009,QE2017}, PBE functional, Yb$^{3+}$ with the $4f$ shell in the core
(norm-conserving potential generated with ONCVPSP 4.0.1~\cite{Hamann2013} from the PseudoDojo
input~\cite{vanSetten2018}, with the Yb atomic mass), PAW potentials for Na, K and Se from pslibrary~\cite{DalCorso2014}, cutoffs 70
and 560\,Ry, $6\times6\times6$ Monkhorst--Pack mesh, measured cells (\KYS: $a=4.1149$, $c=22.6911$\,\AA\ at
200\,K~\cite{Xing2021}; \NYS: $a=4.0568$, $c=20.772$\,\AA~\cite{Gray2003,Xing2021}), Se coordinate relaxed. Zone-center phonons, Born charges
and the electronic dielectric tensor from linear response~\cite{Baroni2001}. The \NYS\ calculation uses the same
setup on its measured cell. The PBE gap of the \KYS\ calculation is 1.96\,eV. The fixed measured cells carry residual
pressures of 11 and 6\,kbar. The acoustic sum rule is imposed on the force constants and the charge-neutrality rule on
the Born charges. The raw violations reach $0.2\,e$, and how the correction is distributed between Yb and Se changes $u_{\rm rel}$ by
a few percent. With the $4f$ shell in the valence (PBE$+U$, $U=8$\,eV) \NYS\ has $u_{\rm rel}=1.040$ and 0.357 and
$\varepsilon_0=17.90$ and 9.88, against 1.092, 0.381, 17.99 and 9.96 with the shell in the core.
For \KYS\ a $8\times8\times8$ mesh changes $u_{\rm rel}$ from 1.105 to 1.078 in the
plane ($-2.4\%$) and from 0.321 to 0.320 along $c$, $\varepsilon_\infty$ from 6.29 to 6.09 and $\varepsilon_0$ from 15.51 to
14.92 in the plane, and the $E_u$ modes by at most 0.3\,cm$^{-1}$, while the Born-charge violation drops to
$-0.02\,e$; the in-plane contribution $\propto\lambda_\perp^2/\varepsilon_0$ changes by about 1\%. Because $u_{\rm rel}\propto Z^*/\omega_{\rm TO}^2$, and the computed Raman lines lie 2 to 6\% from the measured ones, depending on the temperature at which the $E_g$ line is taken~\cite{Pai2024}, an error of 3 to 6\% in $\omega_{\rm TO}$ and a few percent in $Z^*$ give an uncertainty of 10 to 15\% in $u_{\rm rel}$ and 20 to 30\% in $\delta\varepsilon$.

\begin{table}[h]
\caption{Zone-center transverse-optical frequencies (cm$^{-1}$), Born charges, dielectric constants (in-plane, $c$)
and the Yb-against-Se displacement per unit field, from the $4f$-in-core calculations. Measured Raman lines of \NYS\ from Ref.~\cite{Pai2024}, where the $E_g$ line moves from about 121 to 126.5\,cm$^{-1}$ between 3 and 260\,K.}
\label{tab:dfpt}
\begin{ruledtabular}
\begin{tabular}{lll}
 & \KYS & \NYS\\
\hline
relaxed Se $z$ (Yb origin) & 0.26512 & 0.2573 (0.2576(2) from Ref.~\cite{Gray2003})\\
relaxed Yb--Se--Yb (deg) & 93.04 (measured 93.13(2)~\cite{Xing2021}) & 91.78 (91.93(13) from Ref.~\cite{Gray2003})\\
$E_g$, $A_{1g}$ & 128.4, 167.0 & 128.5, 167.5 (measured 124.4, 172.8)\\
$E_u$ & 94.2, 127.9 & 106.1, 139.4\\
$A_{2u}$ & 149.9, 174.8 & 159.3, 187.8\\
$Z_{\rm Yb}$ & $+4.38$, $+1.71$ & $+4.34$, $+1.82$\\
$\varepsilon_\infty$ & 6.29, 4.48 & 6.88, 4.92\\
$\varepsilon_0$ & 15.51, 7.78 & 17.99, 9.96\\
$u_{\rm rel}$ (\AA\ per V/\AA) & 1.105, 0.321 & 1.09, 0.38\\
$v$ (\AA$^3$) & 110.91 & 98.69\\
\end{tabular}
\end{ruledtabular}
\end{table}

\emph{Displacement.} A static field $\bm E$ displaces the ions by $\bm u=\mathcal C^{+}Z^{\mathsf T}\bm E$, with $\mathcal C^+$ the
pseudoinverse of the force-constant matrix on the optical subspace. The coordinate that enters the DM vector is
$u_{\rm rel}=u_{\rm Yb}-\frac12(u_{\rm Se1}+u_{\rm Se2})$ along the field, with Se1 and Se2 the two Se of the primitive cell.
The Raman-active $E_g$ and $A_{1g}$ modes carry no mode charge, and the \NYS\ $E_g$ line hybridizes with the first crystal-field level at 117\,cm$^{-1}$, forming a vibronic bound state at 151\,cm$^{-1}$~\cite{Pai2024}, so they constrain the force constants only loosely.
The displacement is set by the infrared-active $E_u$ (in-plane) and $A_{2u}$ ($c$-axis) modes, and in the plane the 128\,cm$^{-1}$ mode alone contributes
8.2 to $\varepsilon_0$. Neither these modes nor the static constants have been measured, and infrared or terahertz
reflectivity would test them.

\emph{Reciprocity.} The free energy $F(\bm E,\bm K)$ gives the dipole $-\partial F/\partial E_a$ and the force on the
ions $-\partial F/\partial u$. The dipole $\lambda_aK^a/N$ per Yb equals the Born-charge dipole of the displacement driven by the DM force $J_1c_aK^a/N$ (forces $-J_1c_aK^a/N$ on Yb and $+J_1c_aK^a/(2N)$ on each Se), by the symmetry of $\mathcal C^+$.

\section{Dzyaloshinskii--Moriya derivatives}\label{sec:dm}

This section describes the superexchange model and the parameter grid behind $\lambda_\perp$ and
$\lambda_\parallel$.

\emph{Model.} The exchange between two Yb$^{3+}$ ($4f^{13}$) ions bridged by two Se is computed from the
$f^{13}$--$f^{13}$ processes through the Se $p$ orbitals with $f^{12}$ intermediate multiplets~\cite{Rau2018}, with charge-transfer energy $\Delta=4$\,eV, $f$--$f$ Coulomb energy $U=5$\,eV and Coulomb energy $U''=3$\,eV of two holes on one Se, all assumed, and projected onto the ground doublet of the crystal field. The Slater--Koster $f$--$p$ hoppings scale as $V_\sigma\propto r^{-n}$, with $V_\pi=\rho V_\sigma$, $\rho=-0.3$, $-0.5$, $-0.8$ and $n=4$ to 6. The crystal field of \KYS\ is that of Scheie \emph{et al.}~\cite{Scheie2023} (parameters $B_2^0=-0.16$,
$B_4^0=0.004$, $B_4^3=-0.15$, $B_6^0=0.00038$, $B_6^3=0.0143$, $B_6^6=0.0103$\,meV, Stevens normalization); it gives
levels at 0, 17.61, 23.30, 32.18\,meV against the measured 0, 17.1(3), 23.24(5), 31.93(5)\,meV, the ground doublet
$0.784|{-\tfrac52}\rangle-0.447|{+\tfrac12}\rangle-0.430|{+\tfrac72}\rangle$ against $0.78(3)$, $-0.44(4)$, $-0.44(3)$,
and $g_{ab}=2.955$, $g_c=1.802$ against $3.0(2)$, $1.8(6)$~\cite{Scheie2023}. Of their two crystal-field
solutions~\cite{Scheie2023}, this easy-plane one reproduces the susceptibility, and no resonance measurement constrains
$g_c$ further~\cite{ScheiePC}. The crystal field of
\NYS\ is fitted here to the levels measured by neutron scattering, 15.79, 24.33 and 30.53\,meV~\cite{Zhang2021}, and to
the $g$ tensor measured by electron spin resonance, $g_{ab}=3.13(4)$ and $|g_c|=1.01(1)$~\cite{Ranjith2019}. Five data
leave one-parameter families of exact solutions. In this model the exchange depends only on the ground doublet, and in a
given frame the two $g$ values fix that doublet up to four discrete choices. Two of them give an in-plane Van Vleck
susceptibility near the measured 0.0137\,$\mu_B$/T~\cite{Ranjith2019}, and the other two give values two to three
times larger. Of the first two, the doublet with weights 0.25, 0.19 and 0.56 on $|{\pm\tfrac72}\rangle$,
$|{\pm\tfrac12}\rangle$ and $|{\mp\tfrac52}\rangle$ and $g_c$ opposite in sign to $g_{ab}$, the type of the \KYS\
fit~\cite{Scheie2023}, is favored by the relative intensities of the three transitions in the neutron spectrum of
Ref.~\cite{Dai2021}, about 0.3 for the first and 0.7 to 0.9 for the third relative to the second. The other doublet
reaches the third ratio only with a first ratio near 0.7. The intensities are read from a published color map that
saturates for the two upper levels at small wave vectors, so this preference is moderate. The solutions that reproduce
them also give the measured in-plane Van Vleck susceptibility. An example is $B_2^0=-0.08345$, $B_4^0=0.00244$,
$B_4^3=-0.15238$, $B_6^0=0.00111$, $B_6^3=0.00035$, $B_6^6=0.00953$\,meV, which gives levels at 15.79, 24.33 and
30.53\,meV and $g_{ab}=3.13$, $|g_c|=1.01$. Every solution exceeds the measured $c$-axis slope of 0.026\,$\mu_B$/T at
24 to 26\,T, an upper bound because the magnetization is not yet saturated there~\cite{Ranjith2019}, so the single-ion
model misses part of the $c$-axis response.
The data do not fix the sign of $B_4^3$ and $B_6^3$ together. We take the frame in which the point-charge field of the
Se$_6$ cage gives $B_4^3<0$, as in the \KYS\ fit. The opposite frame would give $\lambda_\perp=0.39$ to 2.6 and a
$\lambda_\parallel$ an order of magnitude larger. The uncertainty of $g$ moves the ends of the \NYS\ range of
$\lambda_\perp$ in Table~\ref{tab:lambda}, 0.49 and 1.32, to 0.48 and 1.39, and those of the central 80\% of
$\lambda_\parallel$ to 0.010 and 0.18. The other doublet, with weights 0.46, 0.07 and 0.48 and $g_c$ of the sign of
$g_{ab}$, would give $\lambda_\perp=0.65$ to 1.89 and a central 80\% of $\lambda_\parallel$ from 0.11 to 0.27\,meV per
V/\AA. The parameters tabulated in Ref.~\cite{Zhang2021} place the first level at 17.5\,meV and give $g_{ab}=2.87$ and
$|g_c|=1.21$. The ranges quoted below span the grid of $\rho$ and $n$ and are not confidence intervals; omitted exchange
paths add a systematic uncertainty that the grid does not bound. For the undistorted bond the DM vector vanishes. The uniform DM vector
$\bar{\bm D}$ is the average over the three bonds of a site, and $c_a=\partial(\bar D_a/J)/\partial u_{\rm rel}$.

\begin{table}[h]
\caption{DM derivatives $c_\perp$, $c_\parallel$ (per \AA) for the \KYS\ geometry at $n=5$, the slopes of the covalent
$4f$--$5d$ channel with respect to $y=-V_{pd}^2/(\Delta_{fd}\Delta_{ct})$, and the clamped-ion ligand channel (units
of $J$ per V/\AA).}
\label{tab:dm}
\begin{ruledtabular}
\begin{tabular}{lrrrrrr}
crystal field, $\rho$ & $c_\perp$ & $c_\parallel$ & $dc_\perp/dy$ & $dc_\parallel/dy$ & ligand, plane & ligand, $c$\\
\hline
Ref.~\cite{Scheie2023}, $-0.3$ & $-1.632$ & $-1.071$ & $+0.205$ & $+0.236$ & $-0.062$ & $-0.001$\\
Ref.~\cite{Scheie2023}, $-0.5$ & $-1.187$ & $-0.447$ & $+0.028$ & $-0.124$ & $-0.053$ & $+0.010$\\
Ref.~\cite{Scheie2023}, $-0.8$ & $-0.887$ & $-0.031$ & $-0.086$ & $-0.309$ & $-0.049$ & $+0.013$\\
\NYS\ fit, $-0.3$ & $-1.804$ & $-0.660$ & $+0.254$ & $+0.059$ & $-0.071$ & $+0.024$\\
\NYS\ fit, $-0.5$ & $-1.343$ & $-0.099$ & $+0.045$ & $-0.271$ & $-0.063$ & $+0.030$\\
\NYS\ fit, $-0.8$ & $-1.034$ & $+0.257$ & $-0.096$ & $-0.435$ & $-0.059$ & $+0.028$\\
\end{tabular}
\end{ruledtabular}
\end{table}

\emph{Further channels.} (i) Covalent $4f$--$5d$ admixture. An off-center Yb mixes $5d$ into $4f$ through the ligands,
$W=\sum_k t(f,p_k)t(p_k,d)/\Delta_{ct}$, with $V_{pd\sigma}=1$ to 2\,eV, $V_{pd\pi}=-0.46V_{pd\sigma}$,
$\Delta_{fd}=4$ to 8\,eV and a separate charge-transfer energy $\Delta_{ct}=2$ to 4\,eV, i.e.\ $y$ from $-0.03$ to $-0.5$. (ii) Point-charge $4f$--$5d$
admixture of ranks 1, 3, 5 from the Se$_6$ cage, both signs. (iii) Ligand charge transfer. A field shifts the
charge-transfer energy through ligand $l$ to $\Delta_l=\Delta+e\bm E\cdot(\bm r_{\rm mid}-\bm r_l)$, and each ligand
amplitude is reweighted by $w_l=[(U+\Delta)/(U+\Delta_l)]^{3/2}$. (iv) Field-induced $4f$--$5d$ mixing by the rank-1
potential $e\bm E\cdot\bm r$, with $\langle4f|r|5d\rangle$ from model radial functions, both signs. Not included are the
asymmetry of the $f$--$f$ intermediate states, the polarization of the Se $p$ shell and local-field factors. For \KYS\ with its measured crystal field the point-charge and field-induced $4f$--$5d$ channels stay below 3\% and 10\% of the in-plane $f$--$p$--$f$ term, and the ligand channel below 6\%.

\begin{table}[h]
\caption{Total couplings $|\lambda|$ (meV per V/\AA) over the full grid of the four channels above together with the
$f$--$p$--$f$ term, for Slater--Koster ratios $\rho=-0.3$, $-0.5$, $-0.8$ and hopping powers $n=4$, 5, 6. The in-plane
totals keep one sign over the whole grid. Along $c$ the sign changes within the grid, and the range given covers 10 to
90\% of the grid, with the full range in parentheses. The last column gives the medians of $\lambda_\perp$ and $\lambda_\parallel$. The totals are $\lambda_a=J_1|(c_a+y\,dc_a/dy\pm p_a)u_{{\rm rel},a}+\ell_a\pm f_a|$, with $p_a$, $\ell_a$ and $f_a$ the point-charge, ligand and field-induced $4f$--$5d$ terms, and every grid point carries equal weight.}
\label{tab:lambda}
\begin{ruledtabular}
\begin{tabular}{lllll}
material, crystal field & $J_1$ (meV) & $\lambda_\perp$ & $\lambda_\parallel$ & medians\\
\hline
\KYS, Ref.~\cite{Scheie2023} & 0.438 & 0.39--0.97 & 0.004--0.17 (0--0.24) & 0.60, 0.055\\
\KYS, \NYS\ fit & 0.438 & 0.46--1.10 & 0.004--0.093 (0--0.16) & 0.68, 0.056\\
\NYS, \NYS\ fit & 0.551 & 0.49--1.32 & 0.012--0.17 (0--0.29) & 0.75, 0.057\\
\NYS, Ref.~\cite{Scheie2023} & 0.551 & 0.41--1.18 & 0.009--0.28 (0--0.42) & 0.66, 0.105\\
\end{tabular}
\end{ruledtabular}
\end{table}

The in-plane coupling is set by the $f$--$p$--$f$ term and keeps its sign and order of magnitude across crystal fields,
hopping ratios, hopping powers and the $4f$--$5d$ channels. At the largest admixture, $|y|=0.5$, the covalent channel
changes the in-plane $f$--$p$--$f$ derivative by $+9$ to $-5\%$ for \KYS\ with its measured crystal field. With the fitted \NYS\ crystal field it changes the derivative by the same amount on the \KYS\ geometry and raises it by 4 to 20\% on the \NYS\ geometry. Over the whole grid the median of $\lambda_\perp$ lies within a factor of 1.6 of the grid ends for \KYS\ and 1.7 for \NYS. The $c$-axis coupling is a near-cancellation and is
uncertain in sign. Varying $\Delta$, $U$ and $U''$ over 2 to 6, 4 to 8 and 1 to 5\,eV changes $c_\perp$ by less than
2\% and $c_\parallel$ by up to 0.02 per \AA, which at $\rho=-0.8$ spans $-0.020$ to $-0.049$. The remaining model uncertainty lies in the pathways included (direct $f$--$f$,
$f$--$p$--$p$--$f$ and $5d$ paths are absent) and in the normalization by the model's own isotropic exchange, which
varies by a factor of ten across $\rho$ while $c$ varies by two. The clamped-ion channels use the macroscopic field,
and a local-field factor $(\varepsilon_\infty+2)/3=2.8$ to 3.0 would raise them toward 0.3 of the $f$--$p$--$f$ term for \KYS\ and 0.4 for \NYS.

\section{Spinon mean field}

This section gives the mass per unit DM field. The $[0,\pi]$-flux state (flux 0 through up and $\pi$ through down
triangles) of Abrikosov fermions with the singlet Fock decoupling of $J_1\bm S_i\cdot\bm S_j$ has $|\chi|=0.3951$, Dirac
velocity $v_D=0.4839J_1a$ and spinon bandwidth $1.185J_1$. A uniform DM vector $\delta D$ along $z$, decoupled as
$(\delta D/4)\sum(\ii\chi_{ij}f_j^\dagger\sigma^zf_i+\mathrm{h.c.})$, opens a Dirac mass $m=A\,\delta D$ with $A=0.342$,
independent of $\delta D$ between $10^{-3}J_1$ and $5\times10^{-2}J_1$. Adding the Fock decoupling of the Heisenberg term in the triplet hopping channel, $+J/8$ per bond for $E^a_{ij}E^a_{ji}$ with $E^a_{ij}=f_i^\dagger\sigma^af_j$, self-consistently lowers it to $A=0.186$. The cutoff $\Lambda=v_Dk_\Lambda=0.92J_1$ follows from a circular Brillouin zone
of the same area per Dirac cone.

\emph{Spinon Fermi surface.} The uniform state, whose spinons form a Fermi surface and which Dai \emph{et al.}\ proposed
for \NYS~\cite{Dai2021}, responds to the field in a different way. With the same decoupling it has $|\chi|=0.329$, and
time reversal together with inversion forbids every spin-dependent spinon bilinear in it~\cite{Iaconis2018}. The field
removes that protection, and the induced DM interaction acts as a spin--orbit coupling of the
spinons~\cite{BalentsStarykh2020,ZhaoLiu2021}. The uniform DM vector shifts the energy of a spinon with spin
$\sigma=\pm1$ along $\delta\bm D$ by $\sigma(\delta D\,|\chi|/2)\sum_n\sin\bm k\cdot\bm a_n$, which is odd in $\bm k$ and
changes sign six times around the Fermi surface. The two spin species are split by up to $0.49\,\delta D$. For a field
along $c$ the bond-resolved remainder of Sec.~\ref{sec:inputs}, $\bm d_\delta\parallel\hat z\times\hat{\bm\delta}$, is a
Rashba coupling that splits the whole Fermi surface by 0.40 to 0.47 times $|\bm d_\delta|$, with the spins in the plane.
Neither term opens a gap. The ground-state energy per site is analytic in the field,
$-0.025\,\delta D^2/J_1-0.0014\,\delta D^4/J_1^3$, whereas the $[0,\pi]$-flux state has
$-0.084\,\delta D^2/J_1+0.031\,|\delta D|^3/J_1^2$, whose cubic term is the mean-field form of its singular response to
the field. The susceptibility to the uniform DM field, $0.050/J_1$ per site at $T=0$, rises approximately as $T^2$, by
5\% at $T=0.033J_1$, while that of the $[0,\pi]$-flux state, $0.168/J_1-0.38\,T/J_1^2$, falls linearly, the mean-field
form of $T^{2\Dadj-3}$. The perturbation is diagonal in $\bm k$, so at this level the Fermi surface does not absorb at
zero momentum, and gauge fluctuations leave its long-wavelength density and current responses of Fermi-liquid
form~\cite{Kim1994}. A field of 100\,kV/cm, with $\delta D\approx10^{-3}J_1$, therefore changes a spinon Fermi surface
at relative order $10^{-6}$, far below the static DM interaction at which a nesting instability was
found~\cite{ZhaoLiu2021}, and the dielectric anomaly would show neither a dependence on bias nor a crossover field.

\section{Exact diagonalization}

This section gives $\chi_K$ and its dependence on cluster size. We used periodic clusters whose supercell vectors
$(p\bm a_1+q\bm a_2,\,r\bm a_1+s\bm a_2)$ with $|\bm a_1|=|\bm a_2|=1$ at $120^\circ$ satisfy $p+q\equiv r+s\equiv0$ (mod
3), so that the $120^\circ$ state fits, chosen to maximize the shortest wrap-around vector:
$(-4,-2;-2,-4)$ for 12 sites and $(-6,-3;-4,-5)$ for 18 sites (shortest wrap $2\sqrt3$), and $(-5,-4;1,-4)$ for 24
sites (shortest wrap $\sqrt{21}$). On all three the classical $120^\circ$ state has nearest-neighbor energy $-3/8$ per
site and every site six distinct neighbors. The second-neighbor sum runs over all $3N$ translated bonds, as for the
infinite lattice. On 12 sites every second-neighbor pair is reached twice by the wrap and on 18 sites the pairs along
one of the three directions are, and those pairs carry $2J_2$, which keeps $J_2$ per site and per bond direction. The
18- and 24-site clusters have no threefold axis, and $K^z$ sums over all three bond directions. On 24 sites no pair repeats. We computed the
ground state in the $S^z=0$ sector by Lanczos and $\chi_K=(2/N)\langle0|K^z(H-E_0)^{-1}K^z|0\rangle$ by solving
$(H-E_0)x=K^z|0\rangle$ in the complement of the ground state with MINRES.

\begin{table}[h]
\caption{Ground-state energy per site, gap to the next state in the $S^z=0$ sector and $\chi_K$ (per site, units of
$1/J_1$) for the $J_1$--$J_2$ model.}
\label{tab:ed}
\begin{ruledtabular}
\begin{tabular}{lllll}
$J_2/J_1$ & 0 & 0.044 & 0.07 & 0.125\\
\hline
$\chi_K$, 12 sites & 7.78 & 6.70 & 5.91 & 3.93\\
$\chi_K$, 18 sites & 9.11 & 6.81 & 5.62 & 3.88\\
$\chi_K$, 24 sites & 18.84 & 15.31 & 13.08 & 8.16\\
$E_0/N$, 12 sites & $-0.6103$ & $-0.5862$ & $-0.5736$ & $-0.5529$\\
$E_0/N$, 18 sites & $-0.5886$ & $-0.5693$ & $-0.5595$ & $-0.5430$\\
$E_0/N$, 24 sites & $-0.5671$ & $-0.5462$ & $-0.5351$ & $-0.5159$\\
gap, 12 sites & 0.863 & 0.676 & 0.524 & 0.252\\
gap, 18 sites & 0.692 & 0.689 & 0.602 & 0.410\\
gap, 24 sites & 0.452 & 0.364 & 0.277 & 0.132\\
\end{tabular}
\end{ruledtabular}
\end{table}

The expectation value $\langle0|K^z|0\rangle$ vanishes on every cluster by the $\pi$ rotation of the spins about $x$. The 24-site cluster
has a smaller gap and a ground-state $\chi_K$ about twice the 18-site one at every $J_2/J_1$, from the $120^\circ$ phase
($J_2=0$) to the middle of the spin-liquid window ($J_2/J_1=0.125$). This ratio is a property of the clusters and does
not locate the phase boundary, and the ground-state values describe temperatures of the order of the finite-size gap.

\emph{Finite temperature.} The static susceptibility follows from the free energy in a uniform chirality field,
$\chi_K(T)=(T/N)\,\partial_h^2\ln Z(h)|_{h=0}$ with $Z(h)=\mathrm{Tr}\,e^{-(H-hK^z)/T}$. A $\pi$ rotation about $x$
maps $K^z\to-K^z$, so $Z$ is even in $h$, and we evaluate $\chi_K=(T/N)[\ln Z(h)+\ln Z(-h)-2\ln Z(0)]/h^2$ at $h=0.01$
and $0.02$ and remove the $O(h^2)$ term by Richardson extrapolation, $(4\chi_{h}-\chi_{2h})/3$. The operator $H-hK^z$
conserves $S^z$ and commutes with lattice translations, so its spectrum is the union of the spectra of the
$(S^z,\bm k)$ blocks, built on translation orbits. On 12 and 18 sites we diagonalize every block. On 24 sites (largest
block 112\,720 states) we use the finite-temperature Lanczos method~\cite{JaklicPrelovsek1994}, diagonalizing blocks of up to 3000 states
fully and treating larger ones with 12 random vectors
and 80 Lanczos steps per block, the same vectors for every $h$; the symmetric difference removes the term linear in $h$
that a complex random vector carries. We average ten independent sets of random vectors at $J_2/J_1=0.044$ and
twelve at $0.07$ and quote the standard error of the mean. It is largest near $0.1J_1$ (up to 2.3\%), at most 1.5\%
from $0.15J_1$ upward, at most 1\% from $0.3J_1$ upward and below $0.1\%$ above $J_1$. The Richardson shift is taken
from the first set; it is below 0.002 from $0.3J_1$ upward and below 2\% at $0.02J_1$. The low-temperature limits,
$15.21(8)$ and $13.01(7)$, approach the ground-state values $15.31$ and $13.08$. On 18 sites, with every block above 200
states treated by the Lanczos method, eight sets of random vectors reproduce the exact curve from $0.3J_1$ upward and fall 3 to 5\% low between $0.1J_1$ and $0.25J_1$, so
the 24-site values below $0.3J_1$ may be low by a few percent.

\begin{table}[h]
\caption{Chirality susceptibility $\chi_K(T)$ per site, in units of $1/J_1$, at $J_2/J_1=0.044$ (\KYS) and $0.07$
(\NYS). 12 and 18 sites, full diagonalization; 24 sites, finite-temperature Lanczos, mean over independent sets of
random vectors with the standard error of the last digits in parentheses (omitted below 0.005).}
\label{tab:chiT}
\begin{ruledtabular}
\begin{tabular}{llllllllll}
$T/J_1$ & 0.15 & 0.2 & 0.25 & 0.3 & 0.4 & 0.5 & 0.75 & 1 & 2\\
\hline
0.044, 12 sites & 6.58 & 6.15 & 5.37 & 4.50 & 3.13 & 2.28 & 1.26 & 0.82 & 0.30\\
0.044, 18 sites & 6.87 & 6.42 & 5.42 & 4.39 & 2.94 & 2.11 & 1.16 & 0.76 & 0.29\\
0.044, 24 sites & 12.42(19) & 8.93(11) & 6.29(7) & 4.61(5) & 2.85(2) & 1.99(1) & 1.09 & 0.73 & 0.29\\
0.07, 12 sites & 5.58 & 5.06 & 4.35 & 3.65 & 2.61 & 1.96 & 1.13 & 0.76 & 0.29\\
0.07, 18 sites & 5.62 & 5.21 & 4.42 & 3.63 & 2.51 & 1.85 & 1.06 & 0.72 & 0.29\\
0.07, 24 sites & 9.77(11) & 6.88(7) & 4.92(5) & 3.71(3) & 2.42(1) & 1.76 & 1.01 & 0.69 & 0.28\\
\end{tabular}
\end{ruledtabular}
\end{table}

From $T=0.4J_1$ upward the values decrease with cluster size, by at most 8\% from 12 to 18 sites and 6\% from 18 to
24 sites, so the bulk $\chi_K$ lies somewhat below the 24-site value there. At $T=0.3J_1$ the three clusters agree
within 5\% at $J_2/J_1=0.044$ and within 3\% at $0.07$. Below $0.25J_1$ the 24-site cluster rises toward its
ground-state value while the smaller clusters saturate, and the bulk behavior there is not fixed by these clusters. We
quote the dielectric response at $T=0.3J_1$, where the size dependence changes sign; the agreement there is a
crossing of the cluster curves, and we assign the bulk value an uncertainty of about 10\%, comparable to the spread
at $0.4J_1$ (8 to 10\%) and below that at $0.25J_1$ (13 to 17\%). The local slope $d\ln\chi_K/d\ln T$ between $0.3J_1$ and $0.4J_1$ is $-1.26$, $-1.40$ and $-1.68$
on 12, 18 and 24 sites at $J_2/J_1=0.044$ and drifts with size, so it does not define an exponent.

\section{Numerical inputs and estimates}\label{sec:inputs}

\emph{Units.} $\varepsilon_{\rm vac}=5.526349\times10^{-3}\,e/(\text{V\,\AA})$ and $1\,e/\text{\AA}^2=16.0218$\,C/m$^2$.
A coupling of 1\,meV per V/\AA\ at $\langle K\rangle/N=1$ gives $P=144.5\,\mu$C/m$^2$ for \KYS\ and
$162.3\,\mu$C/m$^2$ for \NYS.

\emph{Dielectric contribution.} $\delta\varepsilon_{aa}=\lambda_a^2\tilde\chi_K/(J_1\varepsilon_{\rm vac}v)$ with the dimensionless
$\tilde\chi_K=J_1\chi_K$ per site, $\lambda_a^2/J_1$ converted from meV to eV, $\lambda_a$ the coupling of Table~\ref{tab:lambda}, $J_1$ of the material and $v$ the volume per Yb (\KYS\
$110.9$\,\AA$^3$, \NYS\ $98.7$\,\AA$^3$). The static constants $\varepsilon$ are those of the same lattice calculation
(\KYS\ $15.5$ in the plane and $7.8$ along $c$, \NYS\ $18.0$ and $10.0$). Table~\ref{tab:deps} lists
$\delta\varepsilon/\varepsilon$ at $T=0.3J_1$ with the 24-site $\chi_K$ of Table~\ref{tab:chiT}, and at the
24-site low-temperature limit, the largest value these clusters give. At $0.3J_1$ the chirality susceptibility is that
of a correlated paramagnet, so these numbers measure $\lambda$ and do not test the critical scaling of the spin
liquid.

\begin{table}[h]
\caption{Share $\delta\varepsilon/\varepsilon$ of the chirality channel in the static dielectric constant, over the range of
$\lambda_a$ (10 to 90\% of the grid along $c$).}
\label{tab:deps}
\begin{ruledtabular}
\begin{tabular}{lllll}
 & $T$ & $\chi_K J_1$ & in-plane & along $c$\\
\hline
\KYS & $0.3J_1=1.5$\,K & 4.61 & $1.7\times10^{-4}$ to $1.0\times10^{-3}$ & $3.5\times10^{-8}$ to $6.2\times10^{-5}$\\
\KYS & $T\to0$, 24 sites & 15.21 & $5.6\times10^{-4}$ to $3.5\times10^{-3}$ & $1.2\times10^{-7}$ to $2.0\times10^{-4}$\\
\NYS & $0.3J_1=1.9$\,K & 3.71 & $1.7\times10^{-4}$ to $1.2\times10^{-3}$ & $1.8\times10^{-7}$ to $3.6\times10^{-5}$\\
\NYS & $T\to0$, 24 sites & 13.01 & $5.8\times10^{-4}$ to $4.2\times10^{-3}$ & $6.3\times10^{-7}$ to $1.3\times10^{-4}$\\
\end{tabular}
\end{ruledtabular}
\end{table}

\emph{Exchange striction.} A uniform polar displacement $u$ of Yb against Se is odd under the bond-center inversion,
which leaves the symmetric exchange of the bond invariant, so the isotropic exchange is even in $u$,
$J(u)=J(1+\kappa u^2/2)$; the superexchange model of Sec.~\ref{sec:dm} has no linear term, by bond-center inversion, and gives, over its grid, $\kappa=-1.3$ to $-3.7$\,\AA$^{-2}$ in the plane and $-1.8$ to
$-10.6$\,\AA$^{-2}$ along $c$. With $u=u_{\rm rel}E$ the field adds
$\frac12E^2u_{\rm rel}^2\kappa J_1\sum_{\langle ij\rangle}\bm S_i\cdot\bm S_j$, and
$\delta\varepsilon_{\rm str}=-3\kappa J_1u_{\rm rel}^2\langle\bm S_i\cdot\bm S_j\rangle_1/(\varepsilon_{\rm vac}v)$,
negative because $\kappa<0$ and the nearest-neighbor correlation is antiferromagnetic. The 12-site cluster at
$J_2/J_1=0.044$ gives $\langle\bm S_i\cdot\bm S_j\rangle_1=-0.184$, $-0.163$, $-0.125$ and $-0.079$ at $T=0.3$, 0.5, 1
and $2J_1$; the ratio below pairs these with the 24-site $\chi_K$. In the plane, at the same point of the \KYS\
superexchange grid and with the $f$--$p$--$f$ coupling alone, the
ratio $|\delta\varepsilon_{\rm str}|/\delta\varepsilon_K=3|\kappa\langle\bm S_i\cdot\bm S_j\rangle_1|/(c_\perp^2\chi_K)$
is 0.12 to 0.44 at $0.3J_1$, 0.24 to 0.91 at $0.5J_1$, 0.5 to 1.9 at $J_1$ and 0.8 to 3.0 at $2J_1$; for \KYS\ at
$0.3J_1$ the relative striction contribution $\delta\varepsilon_{\rm str}/\varepsilon$ is $-4\times10^{-5}$ to $-1.2\times10^{-4}$ in the plane and $-0.9\times10^{-5}$ to
$-5.6\times10^{-5}$ along $c$. The chirality channel therefore dominates the in-plane response up to $0.5J_1$ at every grid
point and enters with the opposite sign, and striction overtakes it between about $0.55J_1$ and above $2J_1$. In the
$f$--$p$--$f$ model the high-temperature limits $\chi_K=3/(8T)$ and $\langle\bm S_i\cdot\bm S_j\rangle_1=-3J_1/(16T)$
give the ratio $3|\kappa|/(2c_\perp^2)=1.5$ to 5.5, so the crossing occurs at every grid point, and the
bond-dependent DM terms below, which raise the chirality contribution, move it up. Along $c$ the striction is comparable to or larger than the uniform chirality contribution, and the bond remainder below exceeds it. A Kramers doublet at a centrosymmetric site has no linear Stark effect, so the Yb ions add no temperature-dependent
single-ion term below the first crystal-field level.

\emph{Bond-resolved DM components.} The superexchange gives on each bond $\delta\bm D_\delta=J_1C_\delta u_{\rm rel}\bm E$, with $C_\delta$ the derivative tensor of bond $\bm\delta$, of which the bond average is the uniform coupling $\lambda$. For a displacement along $c$ the remainder lies along
$\hat z\times\hat{\bm\delta}$, with slopes of 3.7 to 5.6 per \AA\ against $|c_\parallel|=0.01$ to 1.07, and for an
in-plane displacement it has $z$ components summing to zero over the three bonds. With
SU(2) exchange the susceptibility of $\sum_\delta\delta\bm D_\delta\cdot\bm K_\delta$, with $\bm K_\delta=\sum_i\bm S_i\times\bm S_{i+\bm\delta}$, splits into $|\bar{\bm D}|^2\chi_K$ and
$\chi_E\sum_\delta|\bm d_\delta|^2$, with $\bm d_\delta$ the remainder, $\chi_E$ the susceptibility of the bond combinations that sum to zero (the $E$ channel of $C_3$), and no cross term where the bond correlator is circulant ($C_3$, 12 sites); on 18 sites its row sums $r_\delta$ deviate from their mean $\bar r$ by at most 1.2\%. Because $\sum_\delta\bm d_\delta=0$ the cross term is $2\sum_\delta(r_\delta-\bar r)\,\bar{\bm D}\cdot\bm d_\delta$, at most 1.5\% of the uniform part over the grid. Exact block diagonalization
gives $\chi_E=0.06$ (12 sites) and 0.08 (18 sites) at $0.3J_1$, nearly independent of $T$. At $0.3J_1$ the remainder raises
the in-plane contribution of \KYS\ by 12 to 28\% of the $f$--$p$--$f$ uniform part (18 sites; 9 to 20\% on 12 sites), and
by 9 to 27\% of the totals of Table~\ref{tab:lambda}, to $2.2\times10^{-4}$ to $1.1\times10^{-3}$, and sets the response along $c$, $3\times10^{-5}$ to $1.3\times10^{-4}$, at least twice
the uniform part and larger than the exchange striction. With the anisotropic bond exchange of the superexchange model, the remainder for a
displacement along $c$ mixes into $K^z$ and shifts $c_\parallel$ by $-1.9\times10^{-3}$ to $-5.5\times10^{-3}$ per \AA, that is
$\lambda_\parallel$ by less than $8\times10^{-4}$\,meV per V/\AA. The shift is linear in the bond anisotropy of the
exchange, 0.5 to 0.8\% in this model; the first-principles $|J_{z\pm}/J|=0.022$
to 0.026~\cite{Villanova2023} would raise it to about $3\times10^{-3}$, comparable to the lower end of
$\lambda_\parallel$.

\emph{Exchange anisotropy.} The in-plane contribution requires $\chi_K^{xx}$, which equals $\chi_K^{zz}$ only with SU(2)
symmetry. Full diagonalization of the XXZ $J_1$--$J_2$ model gives, at $T=0.3J_1$,
$\chi_K^{xx}(\Delta_{\rm XXZ})/\chi_K^{xx}(1)=0.99$, 0.91 to 0.93 and 0.79 to 0.84 on 12 sites for $\Delta_{\rm XXZ}=0.97$,
0.75 and 0.5 at $J_2/J_1=0.044$ and 0.071, and 0.88 to 0.91 and 0.76 to 0.82 on 18 sites for 0.75 and 0.5; first-principles estimates give $\Delta_{\rm XXZ}\approx0.96$ to 0.97~\cite{Villanova2023},
and Curie--Weiss fits to \NYS\ suggest about 0.5~\cite{Ranjith2019}. The superexchange model that gives the DM
derivatives yields $\Delta_{\rm XXZ}=1.00$ to 1.01 and bond-dependent terms below 2\% of $J_1$ for both compounds and
both crystal fields, so the easy-plane character of the \NYS\ magnetization
plateaus~\cite{Scheie2024arXiv,ScheiePC} comes from processes the model omits and remains to be quantified. The out-of-plane $\chi_K^{zz}$ grows instead, by up
to 30\% at $\Delta_{\rm XXZ}=0.5$.

\emph{Dirac mass.} At 100\,kV/cm in the plane, Eq.~(3) of the main text with $A=0.186$ to $0.342$, $\Lambda=0.92J_1$
and $\Dadj=1.2$ to $1.6$ gives $m=12$ to 120\,mK for \NYS\ (1.6 to 10\,mK for $\Dadj=1.9$ to 1.95), and the formal
values for \KYS\ are 10 to 91\,mK, below its $T_N$. The mean-field values $m=A\lambda E$ are 1.1 to 5.2\,mK (\NYS) and
0.8 to 3.9\,mK (\KYS). Along $c$ the \KYS\ value is 0.4 to 34\,mK. The mass sets no spectral gap of its own, since the
state that follows is ordered, and it enters the observables as the scale of Eq.~(5) of the main text.

\emph{Crossover field.} With $m(E^*)=T$, Eq.~(5) of the main text gives for \NYS\ $E^*=4$ to 190, 21 to 700 and 73 to
1850\,kV/cm at 20, 50 and 100\,mK over $\Dadj=1.2$ to 1.6 and the ranges of $A$ and $\lambda_\perp$ (15 to 74, 63 to 310
and 190 to 930\,kV/cm at $\Dadj=1.43$). Interdigitated electrodes with 50 finger pairs of 1\,mm length and 10\,$\mu$m
gaps on a cleaved $ab$ face give about 6\,pF with the effective constant $\sqrt{\varepsilon_{ab}\varepsilon_c}\approx13$ of \NYS, where $\varepsilon_{ab}$ and $\varepsilon_c$ are the in-plane and $c$-axis static constants,
so a relative change of $10^{-4}$ in $\varepsilon_{ab}$ changes the capacitance by about 0.3\,fF, some 370 times the 0.8\,aF
resolution of a commercial bridge~\cite{AH2700A}, and 100\,V across the gaps gives 100\,kV/cm. For $\Dadj=1.9$ to 1.95
the crossover field is 220 to 1400\,kV/cm at 20\,mK and 590 to 3700\,kV/cm at 50\,mK. The
linear response needs only a small ac probe voltage and is insensitive to leakage. A continuous bias of 100\,V
dissipates $V^2C/(\rho\varepsilon_{\rm vac}\varepsilon)$ in the crystal, so keeping it below 1\,nW at dilution temperatures
requires a leakage current below 10\,pA, that is $\rho>5\times10^{13}\,\Omega$\,cm ($5\times10^{10}\,\Omega$\,cm for
1\,$\mu$W). Crystals of both compounds, grown from KCl and NaCl flux, are insulating at all
temperatures~\cite{ScheiePC}; with a gap near 2\,eV, leakage at millikelvin temperatures would come from extended
defects or surfaces, which a leakage test at the operating voltage checks directly.

\emph{Competing scales.} Random QSH masses at a density $n_d$ of defects per Yb with short-range correlations have a
disorder variance with eigenvalue $4-2\Dadj$ and a crossover scale $T_{\rm dis}\sim\Lambda[n_d(A\,S/\Lambda)^2]^{1/(4-2\Dadj)}$,
where $S^2$ is the long-wavelength strength of one defect in units of $J_1$; the prefactor carries the same order-one
uncertainty as $m$. Two limits bracket the antisites (paragraph \emph{Charged antisites} below). For antisites bound
to their compensating vacancies, the short-range estimate $S^2\approx6\,\delta D^2$, with $\delta D$ the DM field of the in-plane component of the nearest-site field and the six Yb nearest to the alkali site added incoherently, an upper estimate of the discrete part, gives $T_{\rm dis}$ up to
60\,mK for \NYS\ with the $n_d=0.048$ refined by Dai \emph{et al.}~\cite{Dai2021} and up to 5\,mK for \KYS\ with $n_d=0.002$; the mass at
100\,kV/cm exceeds $T_{\rm dis}$ over the whole parameter range for $n_d<16\%$, and 49\% when $\Dadj\ge1.43$, a density beyond the dilute regime of this estimate. Weaker
screening at 4\,\AA, by up to $\varepsilon_0/\varepsilon_\infty\approx2.6$, multiplies the variance by 6.8, raises
$T_{\rm dis}$ by $6.8^{1/(4-2\Dadj)}$, a factor 3.3 at $\Dadj=1.2$ and 11 at 1.6, and lowers these densities to 2.3\%
and 7.1\%. Uncompensated antisites act through their Coulomb tails. Counting only the two adjacent alkali layers, each with $n_d$ charges per Yb whose in-plane field has the $q\to0$ amplitude derived under \emph{Charged antisites} and keeps half its variance after the angular average, gives the lower bounds $T_{\rm dis}=100$ to 700\,mK for \NYS\ at $\Dadj=1.2$, 18 to 300\,mK at 1.43 and up to 86\,mK at 1.6,
and 13 to 90\,mK for \KYS\ at $\Dadj=1.2$, and the mass then exceeds $T_{\rm dis}$ over the whole parameter range only
for $n_d<0.3\%$, 0.9\% and 2.5\% at $\Dadj=1.2$, 1.43 and 1.6. Uncorrelated charges in all layers make the random field long-range correlated, with a
variance growing as $1/q$ and eigenvalue $5-2\Dadj$, until a charge-neutrality length $\ell$ frozen in at growth cuts
it off, so these uncompensated values are lower bounds on $T_{\rm dis}$ and upper bounds on $n_d$. Crystals of \NYS\
with the antisite density of Dai \emph{et al.}~\cite{Dai2021} thus reach the regime of the field-induced mass only if their
antisites are bound and screened as assumed, and uncompensated antisites must stay below a few tenths of a percent,
the level of \KYS.

\emph{Random valence-bond field.} A defect also changes the exchange on the bonds near it. Random isotropic exchange is
even under time reversal and a spin singlet, so it couples linearly to the spin-singlet monopoles, the order
parameters of valence-bond order, which in the clean crystal only lattice symmetry forbids. Its replica eigenvalue is
$4-2\Delta_M=1.5$ to 2.0 for $\Delta_M=1.26$ to 1.0, comparable to or above the $4-2\Dadj$ of random QSH masses, and it needs no
spin--orbit coupling, so it is the most relevant short-range disorder that survives without it~\cite{IqbalPRB2026}. Charged antisites with Coulomb tails, treated below, can be more relevant. With the matching used for
$T_{\rm dis}$, a density $n_d$ of defects that each change $z=6$ bonds by $\delta J/J$ gives
$T_{\rm VB}=\Lambda[n_dz(\delta J/J)^2]^{1/(4-2\Delta_M)}$, for \NYS\ with $n_d=0.048$ 32, 18 and 5\,mK at
$\Delta_M=1.0$, 1.1 and 1.26 for $\delta J/J=0.01$, and 158, 106 and 44\,mK for 0.05.
The exchange change that one antisite produces has not been computed. This scale is comparable to the field-induced
mass and to the 40\,mK susceptibility peak, so the density thresholds above are upper limits.

\emph{Interlayer coupling.} The first-principles interlayer exchange~\cite{Scheie2024,Villanova2023}, divided by the
measured $J_1$, gives $J_\perp/J_1=0.037$ (\KYS) and 0.074 (\NYS); no measurement bounds it yet~\cite{ScheiePC}. The
rhombohedral stacking places each Yb above the center of a triangle of the next layer, so the three interlayer bonds of
a site carry the phases $1$, $\omega$, $\omega^2$ of the momentum K and the isotropic exchange does not couple the
spin-triplet monopoles of neighboring layers. A threefold axis through a Yb passes through a triangle center of the
next layer and of the layer after it, so this cancellation holds at every order in exchange that is isotropic within
and between the layers, for these two neighbors, and couplings with a derivative have eigenvalue $2-2\Delta_M\le0$.
Every third layer lies site over site, and its triplet coupling, first generated at third order in $J_\perp$, ends
two-dimensional scaling below 2.6\,mK (\NYS) and 0.25\,mK (\KYS) at $\Delta_M=1.0$. The spin-singlet monopoles
$\Phi_{1,2,3}$ escape the cancellation. With SU(2) spin symmetry and their transformations~\cite{Song2019}, the
symmetry of the R$\bar3$m stack and time reversal allow exactly one coupling of adjacent layers,
$\sum_l[\Phi_{1,l}^\dagger\Phi_{1,l+1}+e^{\ii\pi/3}\Phi_{2,l}^\dagger\Phi_{2,l+1}+e^{-\ii\pi/3}\Phi_{3,l}^\dagger\Phi_{3,l+1}+\text{h.c.}]$,
and no triplet coupling. A product of spin singlets needs two spin operators
in each layer, so this term arises at second order in $J_\perp$, with eigenvalue $3-2\Delta_M$, and up to a prefactor
of order one it ends two-dimensional scaling below $T_s=J_1(J_\perp/J_1)^{2/(3-2\Delta_M)}$, that is 35, 10, 1.1 and
0.13\,mK for \NYS\ at $\Delta_M=1.0$, 1.1, 1.2 and 1.26, and 7 and 1.3\,mK for \KYS\ at 1.0 and 1.1. The QSH masses of adjacent layers couple at the same order, $Q_l\cdot Q_{l+1}$ with eigenvalue
$3-2\Dadj$, which sets the relative chirality of the layers below $J_1(J_\perp/J_1)^{2/(3-2\Dadj)}$, about 1\,mK in
\NYS\ at $\Dadj=1.2$, with a sign not fixed here. The spin-triplet bilinears at the M points carry interlayer phases of unit sum and couple with
eigenvalue $3-2\Dadj$, which gives $T_\perp=J_1(J_\perp/J_1)^{1/(3-2\Dadj)}$ of 20\,mK (\KYS) and 84\,mK (\NYS) at
$\Dadj=1.2$, of 1.3\,mK and 9.7\,mK at $\Dadj=1.3$, and negligible values from $\Dadj=1.43$ on; for $\Dadj>3/2$ this
coupling is irrelevant. Interlayer exchange that is anisotropic through spin--orbit
coupling has bond-dependent components that carry angular momentum under the threefold axis, escapes the
cancellation and couples the monopoles of neighboring layers with eigenvalue $3-2\Delta_M$. For an anisotropic part
$aJ_\perp$ this gives $T_\perp'=J_1(aJ_\perp/J_1)^{1/(3-2\Delta_M)}$. For \NYS\ with $a=0.1$ it is 48, 14, 1.8 and 0.03\,mK at $\Delta_M=1.0$, 1.1, 1.2 and 1.3, and with $a=0.3$ it is 140, 55, 11 and 0.5\,mK. For \KYS\ with $a=0.1$ it is 19, 4.6 and 0.4\,mK at $\Delta_M=1.0$ to 1.2. The fraction $a$ is not known. The interlayer and anisotropy scales take $J_1$ as the cutoff, while $m$, $T_{\rm dis}$ and $T_{\rm VB}$ take $\Lambda=0.92J_1$.

\emph{Optical conductivity.} The QSH channel gives $\sigma(\omega)=\omega\lambda^2\chi_K''(\omega)/v$. The scaling window, with
$\hbar\omega$ well above $k_BT$ and the competing scales and well below $0.3J_1$, lies between the largest of $k_BT$, $T_{\rm dis}$, $T_\perp$ (1.8\,GHz for 84\,mK), $T_\perp'$, $T_s$ and, if the easy-plane
anisotropy is relevant, $T_a$, which at its upper end of 2\,K would close the window, and $0.3J_1$ (40\,GHz for \NYS, 32\,GHz for \KYS), and there
$\sigma\propto\omega^{2\Dadj-2}$~\cite{HuhPunkSachdev2013}. Its upper end, $0.3J_1$, is also where the critical regime gives way
to the correlated paramagnet, and an order-of-magnitude estimate there, with $\chi_K''(0.3J_1)$ approximated by the paramagnetic
$\chi_K(T=0.3J_1)$, gives $\sigma=7\times10^{-5}$ to $5\times10^{-4}\,\Omega^{-1}$cm$^{-1}$ for \NYS\ and, in its paramagnet,
$5\times10^{-5}$ to $3\times10^{-4}$ for \KYS, a loss tangent $\sigma/(\omega\varepsilon_{\rm vac}\varepsilon_{ab})$ of $1.7\times10^{-4}$ to
$1.2\times10^{-3}$ and $1.7\times10^{-4}$ to $1.0\times10^{-3}$, equal to the dielectric contributions by construction of this
estimate, and an absorption
coefficient of 0.006 to 0.04\,cm$^{-1}$ in \NYS. Across 2 to 40\,GHz
$\sigma$ rises by a factor 3 to 36 for $\Dadj=1.2$ to 1.6, against 400 for the $\omega^2$ of conserved currents; for $\Dadj$ near 1.9 the rise is 220, and the QSH channel
dominates only below a frequency set by the unknown amplitude of the current channel. The static
coupling applies up to about $0.1\omega_{\rm TO}\approx300$\,GHz. The static magnetic weight for $\bm H$ along $c$,
$\varepsilon\chi_m\approx0.02$ for $g_c=1.01$~\cite{Ranjith2019} and a uniform susceptibility of about $0.08/J_1$ per site, the 18-site value at 0.3 to $0.5J_1$, is comparable
to the QSH contribution $\delta\varepsilon=0.003$ to 0.02, so the $g_c^2$ factor alone does not make the magnetic-dipole
absorption small. A sample at an electric-field antinode of a cavity sees a much weaker microwave magnetic field, which
suppresses it in proportion to the filling of the magnetic-field region, since the wavelength in the crystal, about
1.8\,mm at 40\,GHz, is comparable to the sample. Beyond that, XXZ exchange conserves the uniform $S^z$, so absorption at $q=0$ for $\bm H$ along $c$ comes only from
the bond-dependent $J_{\pm\pm}$ and $J_{z\pm}$ terms, below 2\% of $J_1$ in the superexchange model and $|J_{z\pm}/J|=0.022$ (\NYS) and 0.026 (\KYS) in first-principles exchange~\cite{Villanova2023}. An in-plane microwave field would see $g_{ab}=3.13$
and the non-conserved in-plane spin.

\emph{Normalization of the chirality.} The mass coefficient $A$ and the susceptibility $\chi_K$ both measure the overlap
of $K$ with the QSH mass, and the estimates above take them from two different calculations that do not agree. The mass,
$E^*$ and $T_{\rm dis}$ use the spinon mean field, and the dielectric and absorption numbers use exact diagonalization.
The mean-field vertex with $A=0.342$ gives a static $\chi_K=0.169/J_1$ per site at zero temperature, lowered to about
$0.09/J_1$ by the triplet hopping channel ($A=0.186$), and $0.08/J_1$ at $T=0.3J_1$ with the zero-temperature hopping.
Exact diagonalization at $J_2/J_1=0.07$ gives $3.71/J_1$ at $T=0.3J_1$ and $13.1/J_1$ in the 24-site ground state, 22 and
78 times the zero-temperature mean-field value with $A=0.342$. The same holds for the absorption, where the mean-field
$\chi_K''(0.3J_1)=0.065/J_1$ lies a factor 57 below the value used above. The sum rule
$\langle K^zK^z\rangle/N\ge\chi_K\Delta_{\rm g}/2$, with $\Delta_{\rm g}=0.277J_1$ the 24-site gap of Table~\ref{tab:ed}, puts the spectral
weight of $K^z$ on that cluster at 1.8 per site or more, of which the mean-field vertex, with weight 0.051, carries at most
3\%. Part of the difference is expected, since the mean field keeps only the one-spinon-pair part of a four-spinon
operator. The exact susceptibility also contains weight that is not critical. Its slope in temperature near $0.3J_1$ is steeper than the
critical $T^{2\Dadj-3}$ for $\Dadj=1.2$ to 1.6, the 24-site ground-state value is enhanced by the cluster, and the division into
critical and noncritical parts is not known. The critical amplitude of $K$ is therefore not fixed by these calculations.
If it took the exact-diagonalization value, that is if $A$ were larger by $\sqrt{22}$ to $\sqrt{78}$, a factor 4.7 to 8.8, $E^*$ would fall by
this factor, the mass at 100\,kV/cm would rise by 2.4 to 4.7, and $T_{\rm dis}$ would rise steeply, as $A^{1/(2-\Dadj)}$. The
bound-antisite value for \NYS, up to 60, 9 and 0.6\,mK at $\Dadj=1.2$, 1.43 and 1.6, would become up to 0.4 to 0.9\,K, 0.13 to 0.4\,K and 0.03 to 0.13\,K, and the density below which the mass exceeds it over the whole parameter range would fall from 16\% to 1.4 to 2.8\%, below the refined
antisite fraction. Bound antisites at this fraction could then cut off the critical regime at 50\,mK over most of the range of $\Dadj$. If instead the critical
amplitude were the mean-field one, the critical part of the static response and of the absorption would be smaller than the numbers given above by one to two orders of
magnitude. The estimates of $E^*$, $m$ and $T_{\rm dis}$ and those of the critical dielectric and absorption signals thus correspond to different amplitudes, and a measured or computed amplitude is needed to combine them. The dielectric constant at
$0.3J_1$ is the response of a correlated paramagnet and needs no critical amplitude, and the exponents, the form of the field and temperature collapse and the polarization of ordered \KYS\
do not depend on it.

\emph{Polarization of \KYS.} The bond chirality in the ordered state is $\langle(\bm S_i\times\bm S_j)^z\rangle=
\sin120^\circ(s^2+\Delta_K)$, with $s$ the ordered moment and $\Delta_K$ the short-range part of the in-plane bond
correlation. Linear spin-wave theory at $J_2/J_1=0.044$ gives $s=0.175$ and $\Delta_K=0.064$, and the chirality
correlator between the farthest bonds, less the squared moment from the farthest spin correlator, gives
$\Delta_K=0.045$ and 0.066 on 18 and 24 sites, still growing with size (0.235 on 12 sites, too small to separate the two).
With the static-moment fraction $f=0.393$ (static moment $0.58(1)\,\mu_B$ from the nuclear Schottky anomaly, maximum
$g_{ab}/2=1.48\,\mu_B$~\cite{Scheie2023}), $s=f/2$ and $\Delta_K=0.065\pm0.02$ give $\langle K^z\rangle/N=0.27$, with a
range of 0.22 to 0.32, and $P_z=0.16$ to $6.5\,\mu$C/m$^2$ (10 to 90\% of the grid; 0.13 to 7.8 over the range of $\langle K^z\rangle$), and the full grid with the largest chirality estimate reaches 11\,$\mu$C/m$^2$. The factorized $3(f/2)^2\sin120^\circ=0.10$ omits $\Delta_K$.
Because $\lambda_\parallel$ changes sign within the grid, the full range reaches zero, so a null result would bound
$|\lambda_\parallel|$ times the chirality and the fraction of layers with aligned chirality, without excluding the
mechanism. A net polarization also requires the same
chirality in every layer; the isostructural NaCrO$_2$ and LiCrO$_2$ show no net polarization in powder samples, which Seki \emph{et al.} tentatively attribute to opposite chirality in alternate layers, inferred from neutron data on LiCrO$_2$~\cite{Seki2008}. A single-$\bm k$ structure at $(\frac13,\frac13,0)$ provides it, and field cooling selects the chirality of
the correlated regions near $T_N$, as in other spin-driven ferroelectrics, although at 10\,kV/cm the field adds at most
0.1\,mK per site, $\lambda_\parallel E\langle K^z\rangle/N$ over the full grid. On a plate 2.5\,mm square and 0.1\,mm thick the polarization releases 1 to 40\,pC on
warming.

\emph{Measured inputs.} $J_1$ of \KYS\ ($0.438(8)$\,meV) is the weighted mean of spin-wave and heat-capacity fits, and $J_2/J_1$
($0.044(5)$) that of these and a reaction-field fit, and those of \NYS\ ($0.551(10)$\,meV, $0.071(15)$) come from one nonlinear
spin-wave fit at 4.7\,T~\cite{Scheie2024}. That fit fixes the field in model units through $h_{\rm sat}=3J_1$, below the
$9J_1/2$ of the isotropic model, so both \NYS\ values are provisional~\cite{ScheiePC}. The fit
fixes $J_2/J_1$ once the field is set~\cite{Scheie2024}, and $\chi_K(0.3J_1)$ is about a quarter larger at
$J_2/J_1=0.044$ than at 0.07. The
saturation field of the $J_1$--$J_2$ model is $9J_1/2$, also for an in-plane field with easy-plane anisotropy at the
level of linear spin waves, and with $g_{ab}=3.13(4)$ from electron spin resonance~\cite{Ranjith2019} the measured 12.52\,T
gives $J_1=0.504(7)$\,meV, 9\% below the fitted value. All
couplings scale as $\lambda\propto J_1$, so this smaller $J_1$ lowers the dielectric contribution, the mass and $T_{\rm dis}$ by
about 9\% and raises $E^*\propto J_1^{-(3-\Dadj)}$ by up to 20\%. \KYS\ orders at $T_N=0.29$\,K with a $120^\circ$ pattern at
$(\frac13,\frac13,0)$, with elastic intensity setting in near 0.3\,K~\cite{Scheie2023}. Its magnetic structure has not
been refined, so the moment direction, the canting, the ordered moment seen by neutrons and the relation between layers,
whose elastic intensity along $L$ is weak, are unknown, and no low-temperature structural refinement exists; the
crystals, grown from KCl flux, are plates 2 to 3\,mm across and 0.1 to 0.5\,mm thick~\cite{ScheiePC}.
\NYS\ shows no order down to 40\,mK; Dai \emph{et al.}\ interpret its continuum in terms of a spinon Fermi surface and
refine 4.8(10)\% Yb on the Na site~\cite{Dai2021}. The crystals of Scheie \emph{et al.}~\cite{Scheie2024arXiv}, grown from NaCl flux,
have a specific heat that suggests less site mixing~\cite{Scheie2024arXiv}, but x-ray refinements of them did not
constrain it, Na being a weak x-ray scatterer~\cite{ScheiePC}. They are plates up to about 0.2\,mm thick, and the 40\,mK peak varies little among the samples of the single
growth batch measured~\cite{ScheiePC}. A nuclear Schottky anomaly in the heat capacity of \NYS\ may signal weak
order~\cite{Scheie2024}. Electron spin resonance gives a strongly anisotropic $g$ tensor, $g_{ab}=3.13(4)$ and
$g_c=1.01(1)$~\cite{Ranjith2019}. The isotropic $J_1$--$J_2$ model behind $\chi_K$ neglects the exchange anisotropy this
implies. It describes \NYS\ only approximately, and a Hamiltonian has not yet been
determined~\cite{ScheiePC}.

\emph{Charged antisites.} A Yb$^{3+}$ ion on an alkali site carries a charge $+2e$ relative to the host. Screened by
$\varepsilon_0=18$, its field at the nearest Yb, 4.2\,\AA\ away at $34^\circ$ from $c$, is 0.09\,V/\AA, about ninety
times the applied 100\,kV/cm. Its long-wavelength effect depends on how it is compensated, since charge neutrality
requires two Na vacancies per antisite. An antisite bound to its vacancies forms a neutral complex with a dipolar far
field, whose random-mass strength vanishes at long wavelength; the complex breaks the threefold symmetry of the alkali
site, so its short-range in-plane field, 0.05\,V/\AA\ at the nearest Yb, acts through $\lambda_\perp$, with a local DM
interaction of 0.05 to 0.12\,$J_1$ in \NYS. An uncompensated antisite acts through its Coulomb tail. In the
uniaxial dielectric its field along $c$ summed over a layer is, by Gauss's law,
$2\pi Q/(4\pi\varepsilon_{\rm vac}\varepsilon_cA_{\rm cell})=1.27$\,V/\AA\ with $\varepsilon_c=10.0$, and acts through
$\lambda_\parallel$. Its in-plane field cancels in the sum over each shell of Yb, a $C_3$ orbit, but falls as
$1/\rho^2$, so its Fourier transform tends to $-\ii\hat{\bm q}\,Q/(2\varepsilon_{\rm vac}\sqrt{\varepsilon_{ab}\varepsilon_c}A_{\rm cell})$, 0.95\,V/\AA, as $q\to0$; the in-plane random mass is then relevant and acts through $\lambda_\perp$. The
antisite also carries its own moment, a further local perturbation. The antisites act as random QSH
masses, a relevant perturbation of the DSL analyzed with the other random channels in Ref.~\cite{IqbalPRB2026}, with
the crossover scale given above. In \KYS\ the K--Yb site mixing refines to $(0.2\pm0.3)\%$ in single-crystal x-ray
diffraction~\cite{Scheie2023}, so this random channel is weak there.

\end{document}